\documentclass[a4paper,fleqn]{cas-dc}

\usepackage[numbers,sort&compress]{natbib}
\usepackage{bbding}
\usepackage{makecell}
\usepackage{pifont}
\usepackage{booktabs}
\usepackage{multirow,array}
\usepackage{makecell}
\usepackage{siunitx}
\usepackage{acronym}

\acrodef{3GPP}[3GPP]{3rd generation partnership project}
\acrodef{AI}[AI]{artificial intelligence}
\acrodef{eMBB}[eMBB]{Enhanced Mobile Broadband}
\acrodef{mMTC}[mMTC]{Massive Machine Type Communication}
\acrodef{URLLC}[URLLC]{Ultra Reliability and Low Latency Communication}
\acrodef{IP}[IP]{Internet Protocol}
\acrodef{ETSI}[ETSI]{European Telecommunication Standard Institute}
\acrodef{w-MSE}[w-MSE]{weighted mean square error}
\acrodef{B5G}[B5G]{beyond 5G}
\acrodef{MAPE}[MAPE]{mean absolute percentage error}
\acrodef{KPI}[KPI]{key performance indicator}
\acrodef{5G}[5G]{fifth generation}
\acrodef{6G}[6G]{sixth generation}
\acrodef{4G}[4G]{fourth generation}
\acrodef{SLA}[SLA]{service-level agreement}
\acrodef{5G/6G}[5G/6G]{fifth and sixth generation}
\acrodef{QoS}[QoS]{quality of service}
\acrodef{OSPF}[OSPF]{Open Shortest Path Protocol}
\acrodef{AC}[AC]{admission control}
\acrodef{SDN}[SDN]{software-defined networking}
\acrodef{VM}[VM]{Virtual Machine}
\acrodef{VNF}[VNF]{Virtual Network Function}
\acrodef{PDB}[PDB]{packet delay budget}
\acrodef{API}[API]{application programming interface}
\acrodef{VTwin}[VTwin]{virtual twin}
\acrodef{GRU}[GRU]{gated recurrent unit}
\acrodef{NMSE}[NMSE]{normalized mean square error}
\acrodef{PTwin}[PTwin]{physical twin}
\acrodef{MPNN}[MPNN]{message passing neural network}
\acrodef{DT}[DT]{digital twin}
\acrodef{NDT}[NDT]{network digital twin}
\acrodef{KSWIN}[KSWIN]{Kolmogorov-Smirnov windowing}
\acrodef{GNN}[GNN]{graph neural network}
\acrodef{MLP}[MLP]{multilayer perceptron}
\acrodef{UDP}[UDP]{User Datagram Protocol}
\acrodef{D-ITG}[D-ITG]{Distributed Internet Traffic Generator}
\acrodef{ML}[ML]{machine learning}
\acrodef{HMPGNN}[HMPGNN]{heterogeneous message passing graph neural network}
\acrodef{LSTM}[LSTM]{Long Short-Term Memory}
\acrodef{DGAT}[DGAT]{dynamic graph attention network}
\acrodef{ONOS}[ONOS]{Open Network Operating System}
\acrodef{LCM}[LCM]{lifecycle management}
\acrodef{TCP}[TCP]{Transmission Control Protocol}
\acrodef{REST}[REST]{REpresentational State Transfer}
\acrodef{RAN}[RAN]{radio access network}
\acrodef{CPS}[CPS]{cyber-physical system}
\acrodef{E2E}[E2E]{end-to-end}
\acrodef{IETF}[IETF]{Internet Engineering Task Force}
\acrodef{ITU}[ITU]{International Telecommunication Union}
\acrodef{TN}[TN]{transport network}
\acrodef{RAN}[RAN]{radio access network}
\acrodef{CN}[CN]{core network}
\acrodef{gNB}[gNB]{gNodeB}
\acrodef{GLPK}[GLPK]{GNU linear programming kit}
\acrodef{UPF}[UPF]{user plane function}
\acrodef{RT}[RT]{ray tracing}
\acrodef{CI}[CI]{confidence interval}
\acrodef{UE}[UE]{user equipment}

\def\tsc#1{\csdef{#1}{\textsc{\lowercase{#1}}\xspace}}
\tsc{WGM}
\tsc{QE}
\tsc{EP}
\tsc{PMS}
\tsc{BEC}
\tsc{DE}

\begin{document}
\let\WriteBookmarks\relax
\def\floatpagepagefraction{1}
\def\textpagefraction{.001}
\shorttitle{End-to-End Network Digital Twin for Intelligent Slice User Allocation in Beyond 5G Dependable Networks}
\shortauthors{Modesto et~al.}

\title [mode = title]{End-to-End Network Digital Twin for Intelligent Slice User Allocation in Beyond 5G Dependable Networks}           
\tnotemark[1]

\tnotetext[1]{This study was financed in part by the Coordenação de Aperfeiçoamento de Pessoal de Nível Superior - Brasil (CAPES); in part by the Innovation Center, Ericsson Telecomunicações Ltda. Brazil; in part by the Conselho Nacional de Desenvolvimento Científico e Tecnológico (CNPq); and in part by the National Institute of Science and Technology (INCT) STREAM, funded by the Brazilian National Council for Scientific and Technological Development (CNPq), process no. 409179/2024-8.}

\affiliation[1]{organization={LASSE, Federal University of Pará},
                city={Belém},
                postcode={66075-110}, 
                state={Pará},
            country={Brazil}}

\affiliation[2]{organization={Ericsson Research},
                city={Indaiatuba}, 
                postcode={13337-300}, 
                city={São Paulo},
                country={Brazil}}

\author[1]{Cláudio Modesto}[type=editor,
                        auid=000,bioid=1, orcid=0009-0005-5184-8030]
\cormark[1]
\ead{claudio.barata@itec.ufpa.br}
\credit{Conceptualization of this study, Methodology, Software}

\author[1]{Heitor Anglada}[orcid=0009-0006-7044-360X]
\ead{heitor.anglada@itec.ufpa.br}

\author[1]{Cleverson Nahum}[orcid=0000-0001-9644-5394]
\ead{cleversonahum@ufpa.br}

\author[2]{Silvia Lins}[orcid=0000-0001-5160-7177]
\ead{silvia.lins@ericsson.com}

\author[2]{Andrey Silva}[orcid=0000-0001-8320-8234]
\ead{andrey.silva@ericsson.com}

\author[1]{Glauco Gonçalves}[orcid=0000-0003-1341-5339]
\ead{glaucogoncalves@ufpa.br}

\author[1]{Aldebaro Klautau}[orcid=0000-0001-7773-2080]
\ead{aldebaro@ufpa.br}

\cortext[cor1]{Corresponding author}
\cortext[cor2]{Principal corresponding author}

\begin{abstract}
Network digital twin (NDT)  technology enables  \textit{what-if} analysis in sensitive and high-cost infrastructure, such as fifth generation (5G) dependable networks. In this sense, this kind of analysis can be done by considering a specific part of this network, for example, by focusing only on aspects of the radio access network or transport network domains. Although focusing on specific domains for virtual replication can provide robust insights, it is also essential to adopt a holistic view of the network that includes all domains for problems that take into account end-to-end (E2E) elements, such as user slice allocation. Motivated by this, we address this problem using an E2E NDT model of a 5G network. We focus on the three main types of 5G slices (dependable communication services): \acf{eMBB}, \acf{URLLC}, and \acf{mMTC}, and use the NDT to determine optimal user allocation per slice, subject to multiple constraints, including capacity and slice reliability. We evaluate the optimal solutions for this problem considering different \ac{TN} topologies, several types of user requirements, and varying scales of the number of user equipment, gNodeBs, user plane functions, and switches. The results show that this kind of E2E NDT platform can be useful for network provisioning, with an acceptable level of tolerance for management tasks in the context of network operators.
\end{abstract}


\maketitle
\section{Introduction}
\Ac{NDT} is an enabling \ac{5G}/\ac{B5G} technology that supports the flexible management of network communication systems in terms of both configuration and deployment~\cite{ndt_ietf, TS28561, itu_digital_twin} by mimicking the target network using models of different natures. Conceptually, this mimicking can be realized through various platform design paradigms, including data-driven (machine learning models) and model-driven (simulator/emulator models) approaches~\cite{bariah2024interplay}. With this technology, network modifications can be tested in a virtual environment, referred to as the \ac{VTwin}, without directly affecting the production environment, known as the \ac{PTwin} \cite{abenathar2025, bariah2024interplay, ohlen2022, TS28561}. These capabilities make \ac{NDT} platforms a promising and increasingly relevant technology for the development and management of 6G networks~\cite{itu_6g}.

In this sense, the increasing complexity and criticality of emerging \ac{6G} network services have made network dependability an important requirement for future communication systems. Dependability refers to the ability of a system to deliver services that can justifiably be trusted, encompassing attributes such as reliability, availability, safety, integrity, and maintainability~\cite{DETERMINISTIC6G, ahmad2023}. In communication networks, achieving these attributes requires maintaining service continuity and satisfying application-level performance requirements despite dynamic traffic conditions, component failures, and other operational disruptions. This challenge becomes particularly significant in \ac{E2E} scenarios, where the performance and availability of a service depend on the coordinated operation of multiple interconnected network segments and domains. In this regard, \ac{NDT} can play an important role in enabling dependable networks by providing \ac{E2E} network visibility, supporting the prediction of potential service degradations, and allowing the evaluation of alternative configurations and recovery strategies before their deployment in the physical infrastructure~\cite{raza2025}. 

Regarding the state-of-the-art in the \ac{5G}/\ac{B5G} networks, such a platform can be instantiated without considering an \ac{E2E} approach by focusing on specific network domains. For instance, in the \ac{RAN} domain, the \ac{NDT} platform can be realized by modeling \ac{RT} simulators as the \ac{VTwin} of a \ac{PTwin} composed of \acp{gNB} and \acp{UE}~\cite{borges2024, testolina2024, modesto2025, charchar2025}. In this case, we can regard this type of \ac{NDT} platform as following a model-driven approach. For the \ac{TN}, the most representative works adopt a data-driven approach based on \ac{GNN} models~\cite{modesto2026, farreras2025gnnetslice, Wang2022, Ferriolgalmes2022, abenathar2025, guemespalau2026}. In this paradigm, the \ac{TN} is abstracted as a graph so that \acp{GNN} can capture the relationships between the network flows traversing the network and the links that each flow uses~\cite{modesto2026}. This kind of \ac{NDT} is used for \ac{QoS} prediction, such as delay, jitter, and packet loss. Following this data-driven approach, for the \ac{CN}~\cite{tao2024}, sequence models such as Seq2Seq~\cite{Sutskever2014} and Transformers~\cite{Vaswani2017} have been employed to learn the procedural behavior of \ac{5G} Core control plane functions from their signaling interactions, enabling the construction of a data-driven \ac{DT} of the control plane.

Considering the \ac{E2E} perspective, we have some works that explore this kind of platform in a high-level way, without an effective implementation~\cite{sun2025} and in a model-driven approach, using simulated software to model all \ac{5G} network domains~\cite{rodrigo2023}. For this work, we consider the \ac{QoS} prediction task in an \ac{E2E} manner. To enable this, several technological challenges arise, as multiple tools and components must be properly orchestrated to operate together and form a functional \ac{5G} network, along with the \ac{RAN}, \ac{TN}, and \ac{CN} domains. To the best of our knowledge, such a comprehensive and integrated \ac{NDT} platform is not readily available in the existing literature, considering a data-driven approach. Thus, this current perspective on the state-of-the-art of \ac{NDT} implementation demonstrates that there is room for improvement, intending to consider a \ac{NDT} implementation of the \ac{B5G} network. Given this motivation, we address this underexplored gap in the literature related to \ac{E2E} \ac{NDT}, proposing a data-driven \ac{E2E} \ac{NDT} for a \ac{B5G} network that considers all domains within this \ac{B5G} network. In this sense, we assume a \ac{PTwin} environment in which the RAN has multiple \acp{gNB} and \acp{UE}, with a \ac{TN} evaluated considering different network topologies and a \ac{CN} encompassing all entire \ac{B5G} network functions. To mimic this \ac{PTwin}, we propose a \ac{GNN} model based on RouteNet-Fermi~\cite{Ferriol2023} with an attention mechanism~\cite{modesto2026, Modesto2024} as \ac{VTwin} intended to predict per-flow delay and packet loss. With this platform, we then address the slice user allocation problem, considering that we have a set of users that should be allocated to a set of pre-defined slices, taking into account constraints related to slice capacity and reliability, this last one an important for dependable networks. Thus, this use case is related to the assessment for the provision of the slice service for different users, also known as differentiated connectivity~\cite{ericsson2026}.

Therefore, our main contributions in this paper are:
\begin{itemize}
    \item A data-driven \ac{E2E} \ac{NDT} for a \ac{B5G} network. This \ac{NDT} platform works on demand in terms of the number of nodes for each domain, providing flexibility for different network scales;

    \item A \ac{3GPP}-aligned use case for network slice user allocation using an optimization model to evaluate network configurations under diverse dependable network profiles and service conditions.
    
    \item Datasets containing \ac{E2E} traffic networks, considering topologies of different scales. This dataset contains traces from traffic that starts from \ac{UE} in the \ac{RAN} to the \ac{UPF} in the \ac{CN}. Furthermore, all \ac{NDT} platform configurations and evaluation scripts will be released in a repository, fostering reproducibility;\footnote{\url{https://github.com/lasseufpa/e2e-ndt}}

\end{itemize}

The remainder of this paper is organized as follows: in Section~\ref{sec: related_works}, we present the main studies that adopt an \ac{E2E} \ac{NDT} strategy for \ac{B5G} networks, distinguishing between partially \ac{E2E} approaches, which do not cover all \ac{5G} network domains, and fully \ac{E2E} approaches, which include all domains. In Section \ref{sec: e2e_ndt}, we present the system model adopted in this work, including the mathematical formulation of all network elements, such as the definitions of all network domains, users, and network slices. Considering these formulations, we also formalize the slice user allocation problem addressed in this work, considering the \ac{E2E} \ac{NDT} constructed. In Section~\ref{sec:experiments}, we present the experiments used to evaluate reliability, considering different network topologies in all network domains. This includes varying, for instance, the number of \acp{gNB} and \acp{UE} in the \ac{RAN}, the \ac{TN} topology in terms of the number of network switches, and the number of \acp{UPF} in the \ac{CN} domain. In these experiments, Section~\ref{sec:results} discusses the main results obtained, considering a user slice allocation analysis. Finally, Section~\ref{sec:conclusions} concludes this paper by summarizing the contributions of this work and outlining directions for future work.
\newcommand{\xmark}{\ding{55}}%
\newcommand{\cmark}{\ding{51}}

\begin{figure*}[!h]
    \centering
    \includegraphics[scale=0.5 ]{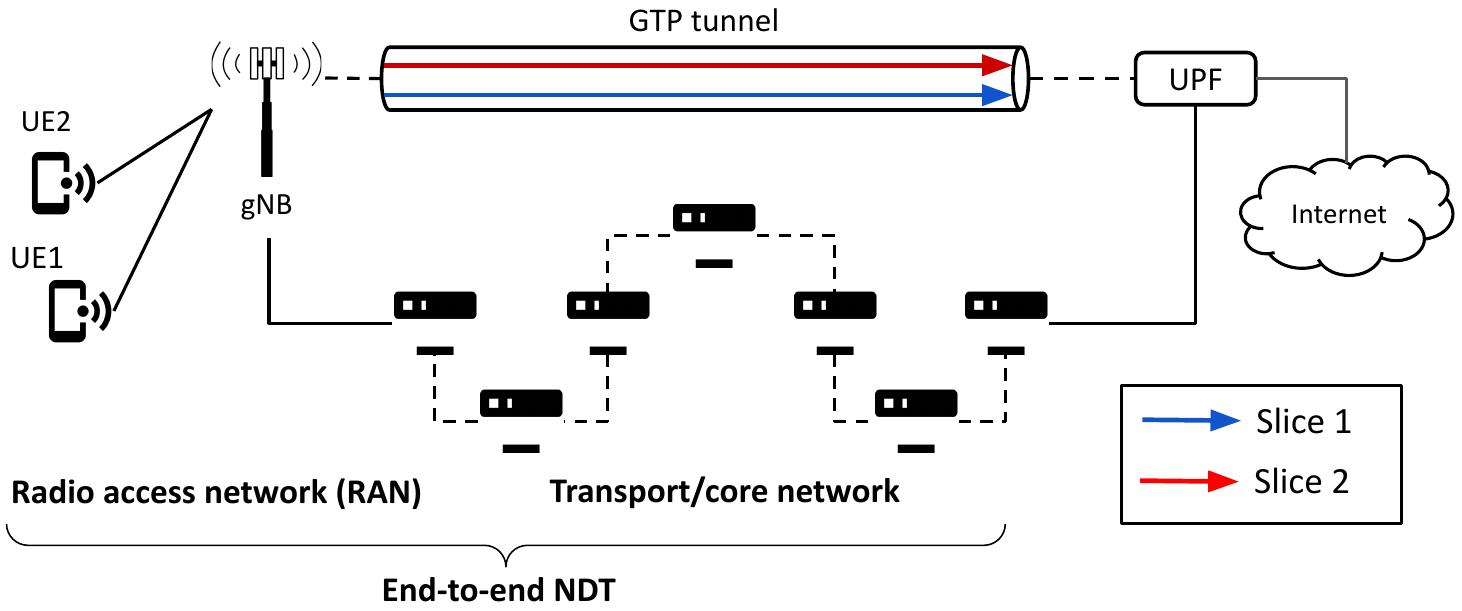}
    \caption{Example of a 5G architecture in a perspective of all domains. In this case showing a configuration with 2 \acp{UE}, 1 \ac{gNB}, 1 \ac{UPF}, 7 switches and 2 network slices.}
    \label{fig:e2e_ndt}
\end{figure*}

\section{Related Work}
\label{sec: related_works}

In this work, we assume that a \ac{B5G} \ac{E2E} \ac{NDT} platform considers all the aforementioned network domains in the \ac{PTwin}: \ac{RAN}, \ac{TN}, and \ac{CN}. However, some related works, despite adopting the \ac{E2E} terminology, introduce certain simplifications and do not necessarily cover all domains in their implementations and evaluations. To better characterize these contributions, we organize the related works according to the network domains considered in their respective \ac{PTwin} implementations.
 
In this sense, several works adopt an \ac{E2E} perspective but focus exclusively on the \ac{TN}. For example, Wang et al.~\cite{Wang2022} proposed an \ac{E2E} \ac{GNN}-based \ac{NDT} for network slice management, considering only data collected from the \ac{TN} as part of the \ac{PTwin}. A similar contribution in the context of network slicing is presented by Farreras et al.~\cite{farreras2025gnnetslice}, who propose a \ac{GNN} designed to predict different \ac{QoS} metrics to help network operators monitor \ac{SLA} compliance in the \ac{TN}. Yaqoob et al.~\cite{Yaqoob2024} also proposed a partial implementation of an \ac{E2E} \ac{NDT} for network slicing using datasets obtained from simulators such as OMNeT++~\cite{Varga2001}. The authors considered several network topologies of different sizes to train and evaluate the performance of their GNN-based \ac{VTwin}. Similarly, Abishek et al.~\cite{Abishek2025} focus exclusively on the \ac{TN}, but, in contrast to data-driven methodologies, adopt a model-driven approach based on intent-based networking and large language models to instantiate a \ac{VTwin}. Their implementation leverages Mininet-Optical~\cite{mininetoptical} and containerlab~\cite{containerlabContainerlabIndex} to provide a virtual representation of transport infrastructure comprising optical and \ac{IP} networks.

Other contributions extend the scope of the \ac{PTwin} by incorporating both the \ac{RAN} and \ac{TN}. For example, Ramirez et al.~\cite{ramirez2022} considered these two domains and employed different enabling technologies to construct a model-driven \ac{NDT}. Specifically, they used GNS3~\cite{gns3} to simulate the \ac{TN} and Altair\textsuperscript{\textregistered} Feko\textsuperscript{\textregistered}~\cite{virtualcaeAltairFeko} to simulate radio propagation behavior in the \ac{RAN} domain.

Another category comprises works that consider the \ac{RAN} and \ac{CN}, without explicitly modeling the \ac{TN}. Min et al.~\cite{Min2024}, for example, proposed a simplified, non-closed-loop \ac{NDT} platform that uses data from different public \ac{4G} network datasets to construct the \ac{VTwin}. Their approach supports network traffic prediction using deep learning models, including recurrent neural networks and transformers. Similarly, Navidan et al.~\cite{navidan2026} proposed an \ac{E2E} \ac{NDT} framework called AIDITA to improve the robustness of \ac{AI} models for traffic prediction. Their approach combines generative \ac{AI} for synthetic data generation with continual learning for model adaptation. Since the \ac{TN} is not explicitly considered, the authors provide a more detailed representation of the \ac{RAN}, accounting for the different components of a disaggregated \ac{gNB}, including the central unit, distributed unit, and radio unit. Babaei and Can~\cite{babaei2026} also adopt a data-driven approach, employing machine learning models such as random forests and gradient boosting to predict individual network \acp{KPI} and support proactive \ac{SLA} assurance through a closed-loop framework that incorporates automated \ac{RAN} reconfiguration. Cakir et al.~\cite{cakir2026} propose a Distributed-\ac{NDT} architecture that decouples synchronization from model execution. In their approach, \ac{NDT} Synchronizers located near network elements handle telemetry collection and preprocessing, while \ac{NDT} Functions perform inference on an abstracted and synchronized network state. Their evaluation uses an emulated \ac{5G} slice-management testbed and demonstrates reduced synchronization latency compared with centralized and partially distributed baselines. However, the \ac{TN} lacks an explicit topology characterization, despite its importance in determining cross-domain \ac{E2E} delay.

Finally, some contributions advance the state of the art in \ac{E2E} \ac{NDT} by incorporating all three network domains, although with different levels of abstraction and implementation fidelity. Tang et al.~\cite{Tang2025}, for example, proposed an \ac{E2E} network slicing framework that combines stochastic network calculus to model deterministic delay guarantees with multi-agent deep reinforcement learning to jointly optimize radio, computation, storage, and bandwidth resources while satisfying reliability constraints. Although the authors provide a comprehensive description of the proposed framework and account for different delay sources across the \ac{E2E} system, their representation introduces some simplifications. In particular, they assume that the placement of virtual network functions within the \ac{TN} is analogous to that in the \ac{CN}. Furthermore, the \ac{RAN} and \ac{CN} are represented as an abstract computational domain rather than being explicitly modeled using real \ac{5G} core functions, which limits the realism of the \ac{E2E} evaluation.

Yaqoob et al.~\cite{Yaqoob2023} also considered a model-driven methodology for mimicking a \ac{B5G} network. The authors proposed a virtualization approach based on UERANSIM~\cite{ueransim2026} and Open5GS~\cite{Mukute2024}, treating these tools as virtual counterparts of the corresponding components in a potential real-world network. Rodrigo et al.~\cite{rodrigo2023} likewise considered all network domains in their \ac{E2E} \ac{NDT} implementation. However, their \ac{VTwin} relies on a model-driven approach that combines several simulators. The discussion of adopting model-driven approaches instead of data-driven ones involves different trade-offs, as discussed in~\cite{bariah2024interplay}. In this case, the main advantage is the possibility of replicating the \ac{PTwin} with high fidelity. However, this comes at the cost of scalability and robustness when replicating the target network. For example, the authors use GNS3 to replicate the \ac{TN}, providing high-fidelity emulation of real network switches. Nevertheless, this approach incurs considerable computational overhead when scaling the network to hundreds of elements. Sun et al.~\cite{sun2025} examine all domains of a \ac{B5G} network and, at a high level of abstraction, outline the associated challenges for an \ac{E2E} \ac{NDT}. They propose a closed-loop methodology intended for an \ac{SLA} assurance use case. Nonetheless, their contribution remains at the conceptual level, without providing a concrete, practically implementable solution or detailing an effective implementation strategy based on, for example, open-source \ac{5G} cores.

Considering the current state of the art, Table~\ref{tab:RelatedWork} objectively compares these works, taking into account which domain is effectively used in their \ac{E2E} \ac{NDT} and the \ac{NDT} approach used to develop their \ac{VTwin}. Noteworthy is that none of the compared works jointly addresses reliability-aware slice user allocation through a fully integrated, data-driven \ac{E2E} \ac{NDT} encompassing the \ac{RAN}, \ac{TN}, and \ac{CN} domains.

\begin{table}[!ht]
    \caption{Comparison of \ac{E2E} \ac{NDT} characteristics considering the use of the \ac{5G} network domains, namely the \ac{RAN}, \ac{TN}, and \ac{CN}, across different NDT approaches used to construct the \ac{VTwin}.}
	\centering
    \scalebox{0.85}{\begin{tabular}{lcccc}
  \toprule
  \textbf{Authors}                                                                                               & \textbf{\ac{RAN}}      & \textbf{\begin{tabular}[c]{@{}c@{}}\ac{TN}\end{tabular}} & \textbf{\begin{tabular}[c]{@{}c@{}} \ac{CN}\end{tabular}} & \textbf{\begin{tabular}[c]{@{}c@{}}NDT approach\\\end{tabular}}\\ \midrule

  \begin{tabular}[c]{@{}c@{}}Ramirez et al., 2022~\cite{ramirez2022}\end{tabular} & \Checkmark & \Checkmark & \xmark & \begin{tabular}[c]{@{}c@{}}Model-driven\end{tabular}\\ \midrule

  \begin{tabular}[c]{@{}c@{}}Wang et al., 2022~\cite{Wang2022}\end{tabular} & \xmark     & \Checkmark& \xmark & \begin{tabular}[c]{@{}c@{}}Data-driven\end{tabular} \\ \midrule

  \begin{tabular}[c]{@{}c@{}}Navidan et al., 2023~\cite{navidan2026}\end{tabular} & \Checkmark & \xmark & \begin{tabular}[c]{@{}c@{}}\Checkmark\end{tabular} & \begin{tabular}[c]{@{}c@{}}Data-driven\end{tabular} \\ \midrule

  \begin{tabular}[c]{@{}c@{}}Rodrigo et al., 2023~\cite{rodrigo2023}\end{tabular} & \Checkmark    & \Checkmark & \Checkmark & \begin{tabular}[c]{@{}c@{}}Model-driven\end{tabular} \\ \midrule
  
  \begin{tabular}[c]{@{}c@{}}Yaqoob, et al., 2023~\cite{Yaqoob2023}\end{tabular} & \Checkmark & \xmark & \Checkmark & \begin{tabular}[c]{@{}c@{}} Data-driven\end{tabular} \\ \midrule
  \begin{tabular}[c]{@{}c@{}}Yaqoob, et al., 2024~\cite{Yaqoob2024}\end{tabular} & \xmark & \Checkmark & \xmark & \begin{tabular}[c]{@{}c@{}} Model-driven\end{tabular} \\ \midrule
  
  \begin{tabular}[c]{@{}c@{}}Min et al., 2024~\cite{Min2024}\end{tabular}    & \Checkmark     & \xmark & \Checkmark & \begin{tabular}[c]{@{}c@{}}Data-driven\end{tabular}  \\ \midrule
  
  \begin{tabular}[c]{@{}c@{}}Tang et al., 2025~\cite{Tang2025}\end{tabular}     & \Checkmark     & \xmark & \Checkmark & \begin{tabular}[c]{@{}c@{}}Data-driven\end{tabular} \\ \midrule
  
  \begin{tabular}[c]{@{}c@{}}Farreras et al., 2025~\cite{farreras2025gnnetslice}\end{tabular}               & \xmark     & \Checkmark & \xmark & \begin{tabular}[c]{@{}c@{}}Data-driven\end{tabular} \\ \midrule
  
     \begin{tabular}[c]{@{}c@{}} Abishek et al., 2025~\cite{Abishek2025}\end{tabular}               & \xmark     & \Checkmark & \xmark & \begin{tabular}[c]{@{}c@{}}Model-driven\end{tabular} \\ \midrule
     \begin{tabular}[c]{@{}c@{}} Sun et al., 2025~\cite{sun2025}\end{tabular}               & \Checkmark     & \Checkmark & \Checkmark & \begin{tabular}[c]{@{}c@{}}No implementation\end{tabular} \\ \midrule
     \begin{tabular}[c]{@{}c@{}} Babaei and Can, 2026~\cite{babaei2026}\end{tabular}               & \Checkmark     & \xmark & \Checkmark & \begin{tabular}[c]{@{}c@{}}Data-driven\end{tabular} \\ \midrule
     \begin{tabular}[c]{@{}c@{}} Cakir et al., 2026~\cite{cakir2026}\end{tabular}               & \Checkmark     & \xmark & \Checkmark & \begin{tabular}[c]{@{}c@{}}Data-driven\end{tabular} \\ \midrule
  
  \textbf{Our work} & \Checkmark & \Checkmark & \begin{tabular}[c]{@{}c@{}}\Checkmark\end{tabular} & \begin{tabular}[c]{@{}c@{}}Data-driven\end{tabular} \\
  \bottomrule
  \end{tabular}}
  \label{tab:RelatedWork}
\end{table}

\section{End-to-end B5G Network Digital Twin}
\label{sec: e2e_ndt}
In this section, we define the mandatory elements of an \ac{NDT} platform, considering an architecture grounded in \ac{IETF}~\cite{ndt_ietf} and \ac{ITU} standardization documents \cite{itu_digital_twin}. Specifically, we formally characterize each domain of the \ac{5G} network, namely the \ac{RAN}, \ac{TN}, and \ac{CN}, as depicted in Figure~\ref{fig:e2e_ndt}. Building on this \ac{B5G} architecture, we describe the organization of traffic users according to their characteristics and associated features. We also introduce the concept of slice reliability, a key metric for the analysis related to slice user allocation presented in this work. Finally, Table~\ref{tab:paper_terms} summarizes the terms used in this work.

\begin{table}[!h]
    \centering
    \caption{Description of terms used.}
    \begin{tabular}{l|l}
    \toprule
        Term & Description \\
    \midrule
         $\mathcal{V}$ & Set of nodes in the 5G network \\
         $\mathcal{E}$ & Set of links in the 5G network \\
         $\mathcal{V}^\text{G}$ & Set of gNB nodes in the \ac{RAN} \\
         $\mathcal{V}^\text{U}$ & Set of UE nodes in the \ac{RAN} \\
         $\mathcal{V}^\text{T}$ & Set of nodes in the \ac{TN} \\
         $\mathcal{V}^\text{C}$ & Set of nodes in the \ac{CN} \\
         $\mathcal{E}^\text{R} $ &Set of edges in the \ac{RAN} \\
         $\mathcal{E}^\text{T}$ & Set of edges in the \ac{TN} \\
         $\mathcal{E}^\text{C}$ & Set of edges in the \ac{CN} \\
         $\mathcal{F}$ & Set of users \\
         $u$ & $u$-th user \\
         $T$ & Total time of a user traffic \\
         $H$ & Period to a slice allocation decision \\
         $s$ & Network slice \\
         $r$ & r-th network slice \\
         $\tau$ & Maximum delay \\
         $z$ & Decision variable \\
         $K$ & Slice service type \\$R_{\text{min}}$ & Minimum reliability \\
         $O$ & Source node traffic \\
         $D$ & Destination node traffic \\
         $C$ & Maximum aggregate bitrate \\
         $\mathbf{x}_{f_u}$ & User feature vector \\
         $\mathbf{x}_{f_j}$ & Link feature vector \\
         $X$ & Per-flow delay random variable \\
         $\mathbf{j}$ & Vector of links used by a flow \\
         $\kappa$ & Percentage of packet loss \\
         $y$ & Ground truth slice type \\
         $\hat{y}$ & Predicted slice type \\
    \bottomrule
    \end{tabular}
    \label{tab:paper_terms}
\end{table}

\subsection{Physical Twin}
The primary element of a \ac{NDT} is the target network that should be used as \ac{PTwin} in the \ac{NDT} platform. In this sense, since we consider a network infrastructure containing the domains of \ac{RAN}, \ac{TN}, and \ac{CN}, 
we define this \ac{B5G} \ac{PTwin} as a 2-tuple graph $\mathcal{G} = (\mathcal{V}, \mathcal{E})$, which $\mathcal{V}$ denotes the set of nodes across all domains in such a way that
\begin{equation}
\mathcal{V} = \mathcal{V}^{\text{U}} \cup \mathcal{V}^{\text{G}} \cup \mathcal{V}^{\text{T}} \cup \mathcal{V}^{\text{C}},
\end{equation}
\noindent which $\mathcal{V}^{\text{U}} = \left\{v_1^\text{U}, v_2^\text{U}, \dots, v^\text{U}_{|\mathcal{V}^\text{U}|}\right\}$, $ \mathcal{V}^{\text{G}} = \left\{v_1^\text{G}, v_2^\text{G}, \dots, v^\text{G}_{|\mathcal{V}^\text{G}|}\right\}$, $\mathcal{V}^{\text{T}} = \left\{v_1^\text{T}, v_2^\text{T}, \dots, v^\text{T}_{|\mathcal{V}^\text{T}|}\right\}$, and $\mathcal{V}^{\text{C}} = \left\{v_1^\text{C}, v_2^\text{C}, \dots, v^\text{C}_{|\mathcal{V}^\text{C}|}\right\}$ represent the sets of network nodes from \ac{RAN} (represented by \acp{gNB}, $\mathcal{V}^\text{G}$, and \acp{UE}, $\mathcal{V}^\text{U}$), \ac{TN}, and \ac{CN}, respectively. Moreover, to organize a \ac{E2E} 5G network and interconnect the nodes among all domains, the set of edges $\mathcal{E}$ in our system model is defined by
\begin{equation}
\mathcal{E} = \mathcal{E}^{\text{R}} \cup \mathcal{E}^{\text{T}} \cup \mathcal{E}^{\text{C}}, 
\end{equation}
\noindent which $\mathcal{E}^{\text{R}} = \left\{e_1^\text{R}, e_2^\text{R}, \dots, e^\text{R}_{|\mathcal{V}^\text{U}|}\right\}$, $\mathcal{E}^{\text{T}} = \left\{e_1^\text{T}, e_2^\text{T}, \dots, e^\text{T}_{|\mathcal{V}^\text{T}|}\right\}$, and $\mathcal{E}^{\text{C}} = \left\{e_1^\text{C}, e_2^\text{C}, \dots, e^\text{C}_{|\mathcal{V}^\text{C}|}\right\}$ represent the sets of network edges from \ac{RAN}, \ac{TN}, and \ac{CN}, respectively. Furthermore, in this \ac{PTwin}, we define a set of network slices $\mathcal{S} = \{s_1,s_2, \dots, s_r, \dots s_{|\mathcal{S}|}\}$, where a network slice instance $s_r$ is defined as a 4-tuple such that 
\begin{equation}
s_r = (K, \tau^r, R_{\text{min}}^r, C^r),
\end{equation}
where $K$ is an integer denoting the slice service type, $\tau^r$ denotes the maximum delay of the $r$-th slice, $R_{\text{min}}^r$ denotes its minimum reliability, and $C^r$ denotes the maximum aggregate bitrate, in \si{Mbits/s}, that can be allocated to the $r$-th slice. Thus, through this \ac{5G} \ac{PTwin}, we also define a set of network traffic users $\mathcal{F} =\{f_1, f_2, \dots, f_u, \dots f_{|\mathcal{V^\text{u}}|}\}$, with a total of $|\mathcal{V}^\text{u}|$ users utilizing the network for a discrete time $t$ during a total time $T$. In this set, the $u$-th user flow traffic instance is defined as a tuple $f_u = (\mathbf{x}_{f_u}, O, D, \mathbf{j}, K)$, which $\mathbf{x}_{f_u} \in \mathbb{R}^4$ denotes a user feature vector through the $r$-th slice, considering that user flow traffic starts in a \ac{UE} $O \in \mathcal{V}^\text{U}$, passes through a \ac{UPF} $D \in \mathcal{V}^\text{C}$, and ends at a network server beyond the \ac{CN}. Finally, the vector $\mathbf{j}$ represents the link indices that a user traverses from a \ac{UE} to an \ac{UPF}. Likewise, each link instance is defined as a tuple $e_j = (\mathbf{x}_{e_j}, \mathbf{i})$, where $\mathbf{x}_{e_j} \in \mathbb{R}^2$ denotes a feature vector characterizing the link’s properties, and $\mathbf{i}$ is a vector of flow indices identifying the flows traversing the $j$-th link. Furthermore, the list of user features monitored in this \ac{PTwin} is defined by Table~\ref{tab:flow_traffic_features}. Each feature is separated by their type, which can be related to the traffic flow or the link of the \ac{B5G} network.

\begin{table}[!h]
    \centering
    \caption{Flow and link features that are extracted to serve as input for training and testing the \ac{VTwin} model (delay and packet loss models).}
    \scalebox{1}{\begin{tabular}{lcc}
    \toprule
       Feature  & Unit & Type \\
       \midrule
       Average traffic rate & \si{bits/s} & Flow \\
       Average packet rate & \si{packets/s} & Flow \\
       Path propagation delay & \si{s} & Flow \\
       Flow packet size & --- & Flow \\    Link capacity & \si{bits/s} & Link \\
       Link load & \% & Link \\
       \bottomrule
    \end{tabular}}
    \label{tab:flow_traffic_features}
\end{table}

Each user traffic flow that traverses this \ac{PTwin} impacts the reliability $R_u^r$ of the $r$-th slice in the \ac{PTwin}, which follows the definition by the 3GPP and the \ac{ETSI}~\cite{TR22261}. This definition states that communication service reliability is the percentage of packets successfully delivered within the required time constraint. Thus, we can mathematically describe it as follows:
\begin{equation}
    R_u^r = (1-\kappa_u)P(X_u < \tau^r),
\label{eq: reliability}
\end{equation}
\noindent where $\kappa_u$ is the packet loss from the $u$-th user, which varies between $0$ and $1$, and $X_u$ is the per-flow delay random variable such that $X_u \sim \mathcal{Y}$ follows an exponential distribution $\mathcal{Y}$. So, using the predicted \ac{QoS} metrics, we can also estimate the reliability for each user.

\begin{figure}
    \centering
    \includegraphics[scale=0.45]{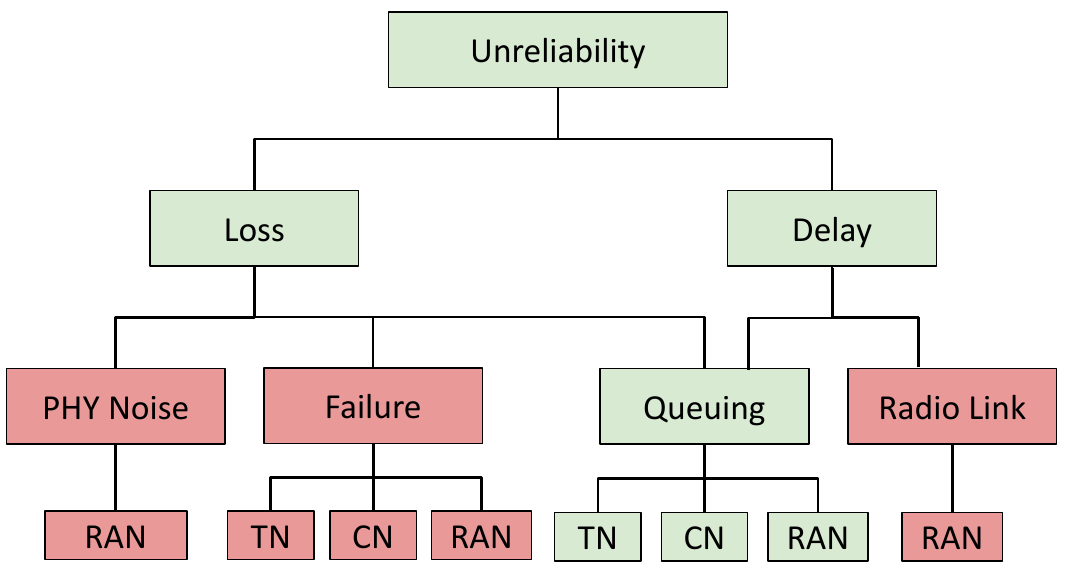}
    \caption{Root causes of unreliability considering events from delay and packet loss.}
    \label{fig:causes_unreliability}
\end{figure}

The assumptions adopted for the reliability metric defined in Eq.~(\ref{eq: reliability}) also delineate the classes and directions of the causes of unreliability assumed in this work. In this context, unreliability is primarily attributed to delay and packet loss effects. These impairments may be induced by heterogeneous events across all \ac{5G} network domains. For instance, packet loss may result from hardware malfunctions in switches within the \ac{TN} or in \ac{gNB} equipment at the base station. Similarly, unreliability stemming from delay can be caused by adverse conditions of channel links in the \ac{RAN}~\cite{Mostafavi2024} or by queuing phenomena occurring in any of the network domains, for example, in the switch buffers. In summary, this taxonomy of causes of unreliability is depicted in Figure~\ref{fig:causes_unreliability}. In this work, we consider only the events and effects marked as green.

\subsection{Virtual Twin}

\begin{figure}
    \centering
    \includegraphics[scale=0.33]{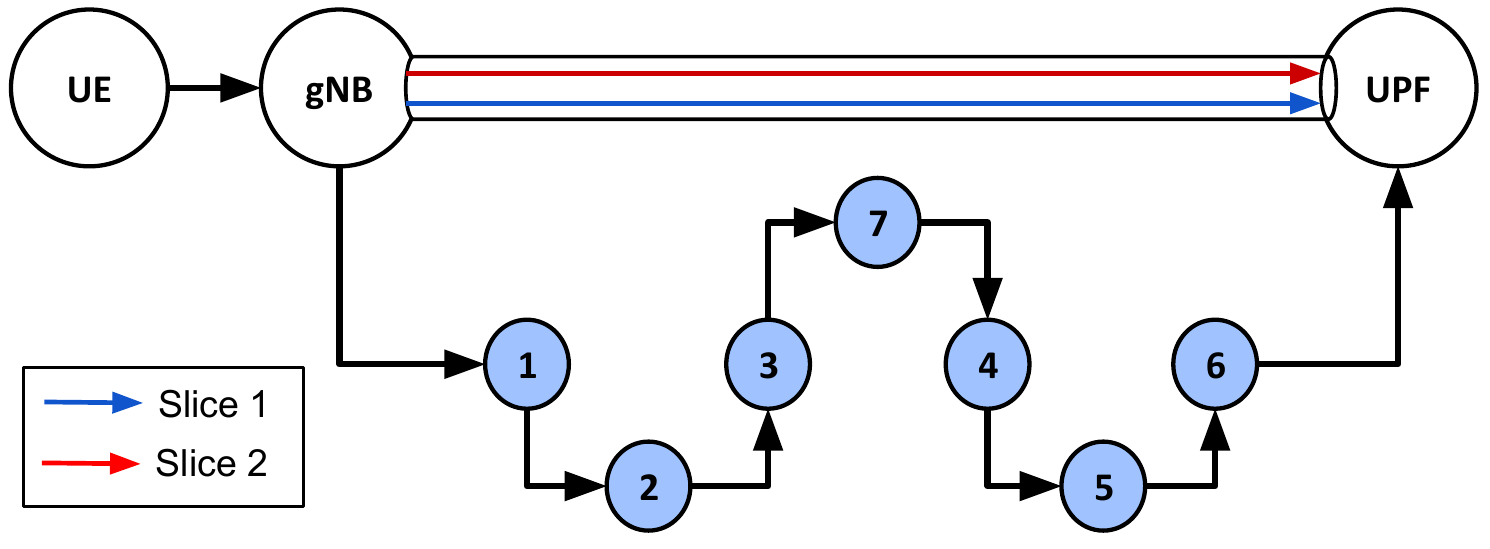}
    \caption{Abstract visualization from the \ac{VTwin} side with respect to the \ac{E2E} \ac{PTwin} assumed in this work. This kind of visualization is valid only for the \ac{QoS} prediction task.}
    \label{fig:gnn_visualization}
\end{figure}

For the \ac{VTwin} model, we used a \ac{GNN} model based on RouteNet-Fermi with an attention mechanism,  the same as that used in \cite{modesto2026}. This model is responsible for predicting packet loss and delay \ac{QoS} metrics, which are subsequently employed to estimate the allocation of each user in the set of slices. To perform the predictions for two different \ac{QoS} metrics, we only make changes in the readout module~\cite{Ferriol2023}. In this context, and with reference to the \ac{PTwin} instance illustrated in Figure~\ref{fig:e2e_ndt}, the \ac{GNN} encapsulates and abstracts the complexity of the whole system by representing each domain traversed by the flow as a distinct node. This simplified representation of the data plane is depicted in Figure~\ref{fig:gnn_visualization}. In this case, we can assume that the origin of a flow starts from a \ac{UE} and can reach the \ac{UPF} before accessing Internet servers. It is important to note that this type of visualization from the \ac{VTwin} perspective with respect to the \ac{gNB} in the \ac{RAN} and the \ac{UPF} for the \ac{CN} is only applicable to the specific task of predicting delays and packet loss. For other categories of \ac{VTwin}, different \ac{gNB} and \ac{UPF} related parameters might be exploited, and the internal representation of the \ac{gNB} itself could also be modified, for example, by adopting a disaggregated architectural approach~\cite{Polese2024}. Similarly, for a \ac{VTwin} whose primary target is the \ac{CN}, additional functionalities beyond the \ac{UPF} may also be considered.

\begin{figure}
    \centering
    \includegraphics[scale=0.36]{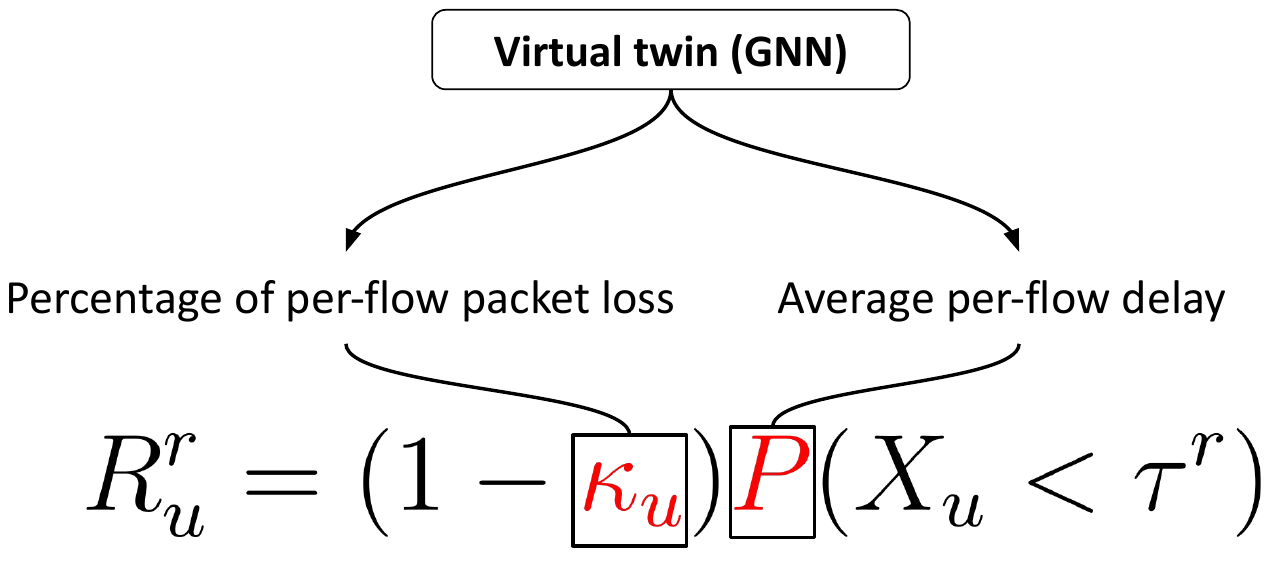}
    \caption{Predicted metrics by the \ac{VTwin} used to estimate the reliability of each user in the \ac{B5G} network.}
    \label{fig:gnn_relationship}
\end{figure}

Furthermore, the reason for estimating two \ac{QoS} parameters is to assess the reliability of the system based on Eq. (\ref{eq: reliability}). In this sense, the predicted per-flow packet loss will be used to estimate $\kappa_u$, and the average per-flow delay is the parameter used to estimate the probability of meeting the maximum delay. In short, we have Figure~\ref{fig:gnn_relationship} depicting the relationship between the predicted \ac{QoS} by the \ac{VTwin} and their use to estimate reliability. With this figure, we can also explain the reason for choosing the exponential distribution since the \ac{VTwin} only provides average \ac{QoS} metrics without standard deviation values. 

\subsection{The Slice User Allocation Problem}
\label{sec:problem_formulation}
In this work, we assume that the slice user allocation problem is addressed using the formulated \ac{B5G} \ac{PTwin}. This problem is inspired by the \ac{3GPP} use case related to support for network automation and network issue inducement~\cite{TS28561}. In this sense, the \ac{NDT} should provide enough information to the network operator regarding reliability $R_u$, defined by Eq. (\ref{eq: reliability}). Then, for each set of users in a given time instant, the \ac{NDT} will provide the \ac{QoS} metrics so that the optimizer can find the optimal slice allocation intended to fulfill the service requirements per slice. Thus, we can formally define this problem as a binary integer linear programming problem with a binary decision variable $z_u^r$, which $z_u^r=1$ represents that the $u$-th user is allocated in the $r$-th slice, and $z_u^r=0$, otherwise. Thus, considering that we should maximize the user allocation per-slice, defined by
\begin{equation}
\mathrm{maximize} \sum_{r=1}^{|\mathcal{S}|} \sum_{u=1}^{|\mathcal{F}|} z_u^{r},
\label{eq: objective_function}
\end{equation}
\noindent 
given that we have the set of traffic users $\mathcal{F}$ and a set of slices $\mathcal{S}$,
such that this objective function is subject to a set of reliability constraints per slice, defined by
\begin{equation}
\begin{aligned}
R_u^r + \left(1 + z_u^r\right) &\geq R_{\text{min}}^r,\\
&\quad \forall r \in \{1,\dots,|\mathcal{S}|\},\quad
\forall u \in \{1,\dots,|\mathcal{F}|\}.
\end{aligned}
    \label{eq: reliability_constraint}
\end{equation}

We also consider a set of bitrate capacity constraints defined by
\begin{equation}
    \sum_{u=1}^{|\mathcal{F}|} B_u z^{r}_u
    \leq C^{r},
    \quad
    \forall r \in \{1,\dots,|\mathcal{S}|\},
    \label{eq:capacity_constraint}
\end{equation}
\noindent where $B_u$ is the average traffic rate of the $u$-th user. Finally, we also define that each user should be allocated to only one slice. Therefore, we also have a related constraint to accomplish this, defined by
\begin{equation}
\sum_{r=1}^{|S|}  z_u^{r} \le 1, \quad \forall u \in \{1,\dots,|\mathcal{F}|\}.
\label{eq: one_slice_constraint}
\end{equation}

\begin{figure}
    \centering
    \includegraphics[scale=0.41]{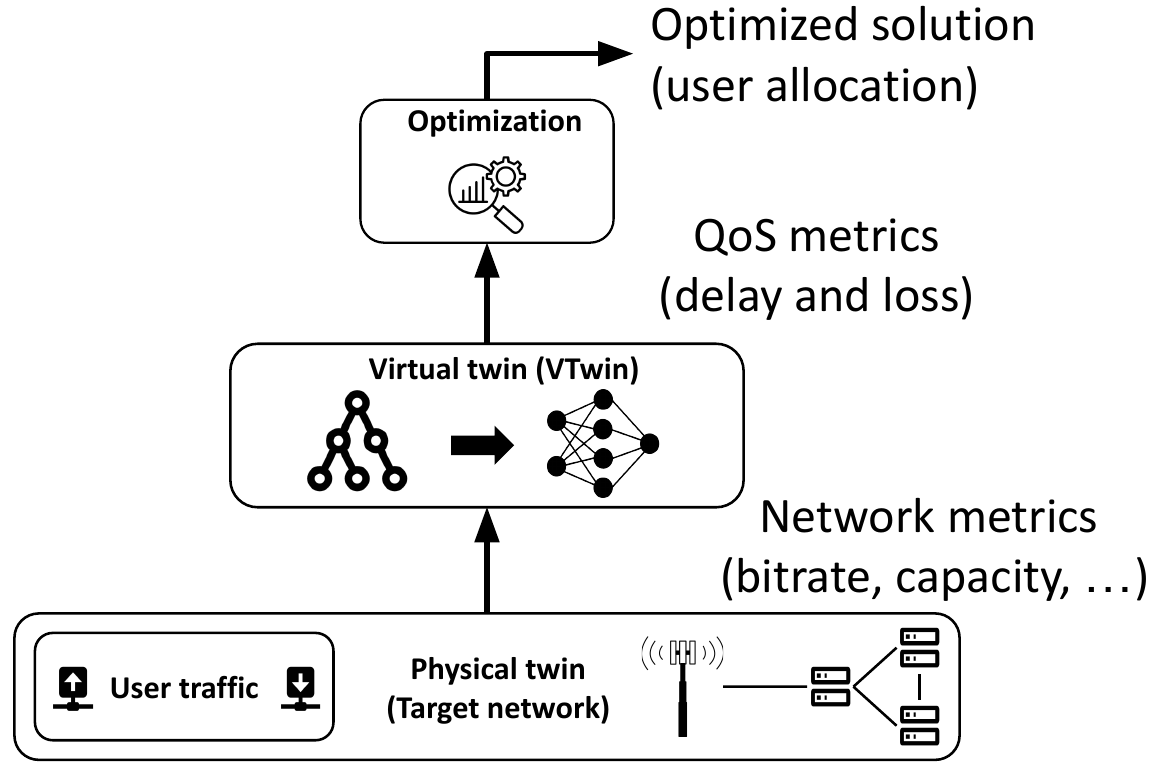}
    \caption{Simplified perspective of an \ac{NDT} considering the target network as the \ac{5G} network, the \ac{VTwin} defined as a \ac{GNN}, and the optimization model that leverages the outputs from the \ac{VTwin} model.}
    \label{fig:ndt_perspective}
\end{figure}

The optimization model will be coupled with the \ac{NDT} intended to provide user allocation across different time intervals. In this sense, Figure~\ref{fig:ndt_perspective} depicts the relationship between all the main elements in the process.

\section{Experimental Design}
\label{sec:experiments}
Once the slice user allocation problem was defined, we designed a set of experiments to demonstrate the applicability of an \ac{E2E} \ac{NDT} and evaluate its performance in network management tasks under flow congestion affecting different network slices. This flow congestion is generated considering that a flow is generated to pass for a link without sufficient capacity.

In terms of \ac{B5G} architecture, we assumed the organization depicted in Figure~\ref{fig:e2e_ndt}. In our experiments, we assumed three different \ac{TN} topologies, namely \textit{Germany}, \textit{PASSION}, and \textit{Synthetic-250}~\cite{modesto2026}, each with 50, 128, and 250 nodes, respectively. Moreover, the network parameters for the other domains of the network depend on the type of \ac{TN} topology in each scenario. For Germany, PASSION, and synthetic-250\footnote{The scripts used to generate this topology are publicly available at \url{https://github.com/lasseufpa/robust-ndt/}} topologies, we assumed numbers of 5, 15, and 15 \acp{gNB} and the same number of \acp{UE}, respectively. For the number of \acp{UPF} in the \ac{CN}, we assumed the same number of \acp{UE} in the \ac{RAN} domain for each topology. In summary, the number of nodes in each scenario can be seen in Table~\ref{tab:number_of_nodes}. Regarding the slice configuration, we assume $|\mathcal{S}|=4$, considering the four main slices from a \ac{B5G} network, namely \acf{URLLC}, \acf{mMTC}, \acf{eMBB}, and best effort, which should be monitored by the \ac{NDT} framework. These slices represent the our dependable communication service profiles.
\begin{table}
    \centering
    \caption{Number of nodes per network domain in each type of scenarios used in the experiments.}
    \begin{tabular}{lcccc}
    \toprule
     Scenarios & $\left|\mathcal{V}^{\text{U}}\right|$ & $\left|\mathcal{V}^{\text{G}}\right|$ & $\left|\mathcal{V}^{\text{T}}\right|$ & $\left|\mathcal{V}^{\text{C}}\right|$  \\
    \midrule
      Small-scale scenario & 5 & 5 & 50 & 5 \\
      Mid-scale scenario & 15 & 15 & 128 & 15 \\
      Large-scale scenario & 15 & 15 & 250 & 15\\
    \bottomrule
    \end{tabular}
    \label{tab:number_of_nodes}
\end{table}

To create our \ac{PTwin} and generate the datasets from it, we constructed the \ac{B5G} network, considering UERANSIM to simulate the \acp{gNB} and the \acp{UE} in the \ac{RAN} domain. For the \ac{TN}, we emulate the switches using Mininet~\cite{mininetsite}. Finally, for the \ac{5G} core, we used Free5GC~\cite{free5gc}. To generate the network traffic from the \ac{UE} passing through the \acp{UPF}, we employed the iPerf~\cite{iperf} traffic generator using a client-server model over the \ac{UDP} protocol to generate network traffic data. To do so, we used a computer equipped with an Intel\textsuperscript{\textregistered} Xeon Silver 4514Y, an NVIDIA\textsuperscript{\textregistered} A2 GPU, and 512 \si{GB} of RAM. This setup was configured using a suite of tools summarized in Table~\ref{tab:emulation_setup} to ensure accurate and reproducible testing conditions. 

\begin{table}[!h]
    \centering
    \caption{Setup configuration used to build our \ac{PTwin}, \ac{VTwin}, and the optimization model.}
    \scalebox{1}{\begin{tabular}{lc}
    \toprule
    Tools & Version \\ 
    \midrule
      Operating system & Ubuntu 20.04 \\
      ONOS & 2.5.9 \\
      Mininet & 2.3.0\\
      Open vSwitch & 2.13.8 \\
      OpenFlow & 1.0 \\
      iPerf & 2.2.0 \\
      UERANSIM & 4.1.0 \\
      GLPK & 4.65 \\
      Pyomo & 6.10 \\
      TensorFlow & 2.14 \\
      Free5GC & 4.1.0 \\
    \bottomrule
        \end{tabular}}
    \label{tab:emulation_setup}
\end{table}

In terms of the characteristics of the dataset generated from this platform for training the \ac{VTwin}, we have Table~\ref{tab:dataset_desc} describing the total number of flows, considering all users in the aforementioned network scenarios. One example accounts for one pair of input features, as described in Table~\ref{tab:flow_traffic_features} corresponding to the respective \ac{QoS} metrics (delay and loss).

\begin{table}
    \centering
    \caption{Number of flows used for training \ac{VTwin} model for delay and packet loss predictions.}
    \begin{tabular}{lccc}
    \toprule
     Scenarios & \makecell{Training \\examples} & \makecell{Validation \\examples} & \makecell{Testing \\examples}  \\
    \midrule
      Small-scale scenario & 10\,600 & 1\,800 & 100 \\
      Mid-scale scenario & 18\,800 & 9\,400 & 100 \\
      Large-scale scenario & 35\,000 & 17\,500 & 400\\
    \bottomrule
    \end{tabular}
    \label{tab:dataset_desc}
\end{table}

Regarding the \ac{VTwin} hyperparameters, the values used in each model are defined in Table~\ref{tab:vtwin_hyperparameters}. As shown in~\cite{Ferriol2023}, for each \ac{QoS} metric to be predicted, we have two neural network architectures. For both, three hyperparameters are considered: the number of iterations in the message passing phase, as well as the flow and link embedding sizes of the input features. These hyperparameter values are based on literature extracted from~\cite{Ferriol2023, Ferriol2022}. With this organization, we trained the \ac{VTwin} models for 150 epochs with a learning rate of 0.001.

\begin{table}
    \centering
    \caption{\ac{VTwin} hyperparameters for the delay and packet loss models.}
    \begin{tabular}{cccc}
    \toprule
    \makecell{Type \\of model} & Iterations & \makecell{Flow embedd.\\ length} & \makecell{Link embedd. \\length} \\
    \midrule
   Delay model  & 6 & 16 & 16 \\
   Loss model  & 8 & 32 & 32  \\
    \bottomrule
    \end{tabular}
    \label{tab:vtwin_hyperparameters}
\end{table}

Upon completion of data generation and collection, and after training the \ac{VTwin}, its predictions are incorporated into the optimization model formulated in Pyomo~\cite{hart2017pyomo}. The resulting optimization problem is subsequently solved using the \ac{GLPK} solver~\cite{gnuGLPKProject}, yielding the final numbers of users per-slice outcomes. For this problem, the use of this solver is acceptable since, in our environment, the average time to obtain the optimal slice allocation is less than 3 \si{ms}.

With this organization, we defined two types of analyzes: those without variation and those with variation of the maximum and minimum values from the constraints. Thus, for the first analysis, each slice has the \ac{QoS} requirements based on the values used in \cite{Khan2022, Thantharate2019}, which are summarized in Table \ref{tab:slice_parameter_requirement} in the row called baseline. The other types of requirements in this table (relaxed, strict, and very strict) are used in the slice allocation sensitivity analysis, which evaluates the accuracy of the slice assignments under different types of requirements. In this sense, we assume that the decision to assign (or change) a user to a slice is made every $H=5$ seconds, considering a user traffic flow total time of $T=100$ seconds for the small and mid-scale scenarios, and $T=400$ seconds for large-scale scenario. We acknowledge that this time interval may be relatively short. However, the \ac{NDT} can be configured to increase or decrease the interval according to the type of test envisioned by the network operator. Since this work presents a proof-of-concept, providing such flexibility is a reasonable design choice. 

\begin{figure*}
    \centering
    \includegraphics[scale=0.52]{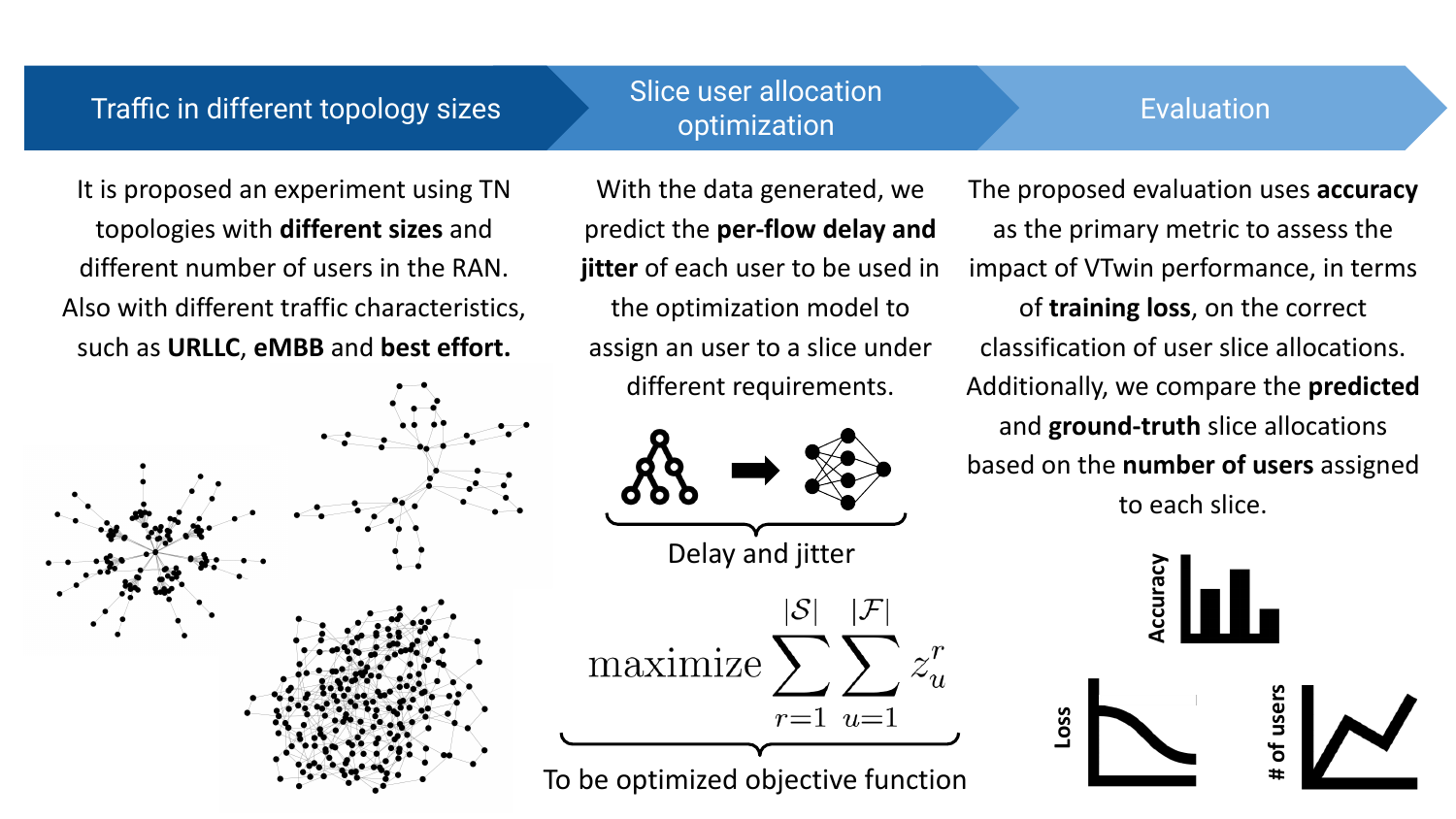}
    \caption{Summary of the proposed experiments using the \ac{E2E} \ac{NDT} to collect data, the \ac{VTwin} operation for predicting \ac{QoS} metrics, the optimization process to assign user to a specific slices under different requirements, and finally the evaluation considering the global accuracy.}
    \label{fig:summary_experiments}
\end{figure*}

Finally, we use the global accuracy across all users, considering the predicted slice $\hat{y}_{u,t}$ for the $u$-th user at the $t$-th time instant and the corresponding ground-truth slice label $y_{u,t}$, to evaluate the impact of the lower- and upper-bound constraint parameters, as defined by
\begin{equation}
    \text{Accuracy} = 
    \dfrac{\sum\limits_{u=1}^{|\mathcal{F}|}
    \sum\limits_{t=1}^{T}\mathbb{1}(y_{u,t} = \hat{y}_{u,t})}{|\mathcal{V}^{\text{U}}|\frac{T}{H}},
\end{equation}
which $\mathbb{1}$ is the indicator function. In summary, the complete pipeline considered in our experiments is depicted in Figure~\ref{fig:summary_experiments}.
\begin{table}[!h]
\centering
\caption{Network slice parameters, considering the minimum reliability, maximum capacity and maximum delay values for different type of requirements.}
\label{tab:slice_parameter_requirement}

\scalebox{0.9}{\begin{tabular}{lcccc}
\toprule
\makecell{Type of \\requirement} & Slice Type  & $R_{\text{min}}$ & \makecell{C} (\si{Mbits/s}) & \makecell{$\tau$} (\si{ms}) \\
\midrule
 \multirow{5}{*}{Relaxed} & URLLC & 0.8 & 1600 & 150 \\ \cmidrule{2-5}
& eMBB & 0.8 & 4000 & 70\\ \cmidrule{2-5}
& mMTC & 0.8 & 2000 & 300\\ \cmidrule{2-5}
& Best effort & 0.4 & 4000 & 700 \\
 \midrule
 \multirow{5}{*}{Baseline} & URLLC & 0.99 & 800 & 60\\ \cmidrule{2-5}
& eMBB & 0.9 & 2000 & 100 \\ \cmidrule{2-5}
& mMTC & 0.9 & 1000 & 300 \\
 \cmidrule{2-5}
& Best effort & 0.5 & 2000 & 500 \\
 \midrule

 \multirow{5}{*}{Strict} & URLLC & 0.99 & 600  & 40\\\cmidrule{2-5}
& eMBB & 0.95 & 1500 & 80\\ \cmidrule{2-5}
& mMTC & 0.95 & 750 & 150 \\
\cmidrule{2-5}
& Best effort & 0.7 & 1500 & 300 \\
 \midrule
 \multirow{5}{*}{Very strict} & URLLC & 0.999 & 400  & 20 \\\cmidrule{2-5}
& eMBB & 0.99 & 1000 & 50\\ \cmidrule{2-5}
& mMTC & 0.99 & 500 & 100  \\
\cmidrule{2-5}
& Best effort & 0.8 & 1000 & 100 \\
 \bottomrule
\end{tabular}}
\end{table}

\section{Results}
\label{sec:results}
\begin{figure}
    \centering
    \includegraphics[scale=0.52]{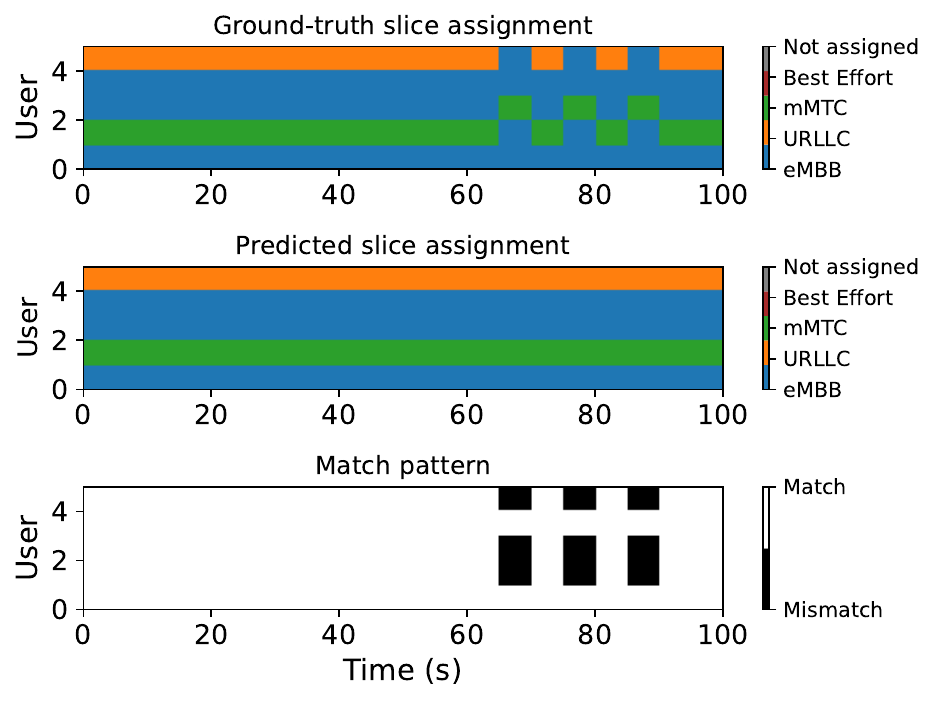}
    \caption{Comparison on slice user allocation using the predicted \ac{QoS} parameters from \ac{VTwin} and their ground truth in a small-scale scenario. In this scenario, it is possible to perceive an acceptable performance of the \ac{VTwin} model, with accuracy greater than 90\%.}
    \label{fig:slice_allocation}
\end{figure}

Considering the environment and experiments, in this section, we present results based on analyzes of slice allocation in different network scales and the sensitivity analysis regarding the slice constraints, in the testing dataset. Thus, in the first analysis, we evaluate the performance of the \ac{VTwin} on the slice user allocation, using the predicted per-flow delay and per-flow packet loss in comparison to when we used the ground truth delay and packet loss in the optimization model. In this sense, Figure~\ref{fig:slice_allocation} depicts this difference, considering the small-scale scenario with 4 out of 5 users experiencing congested links. The matching pattern in this figure compares the difference between the slices allocated to a user using the ground truth \ac{QoS} metrics and the predicted ones. Furthermore, the purpose of inserting congested links in this environment is to generate a characteristic from \ac{3GPP} TS 28.561~\cite{TS28561} network issue inducement use case. In this case, we have a situation of service degradation due to congestion.

\begin{figure}
    \centering
    \includegraphics[scale=0.5]{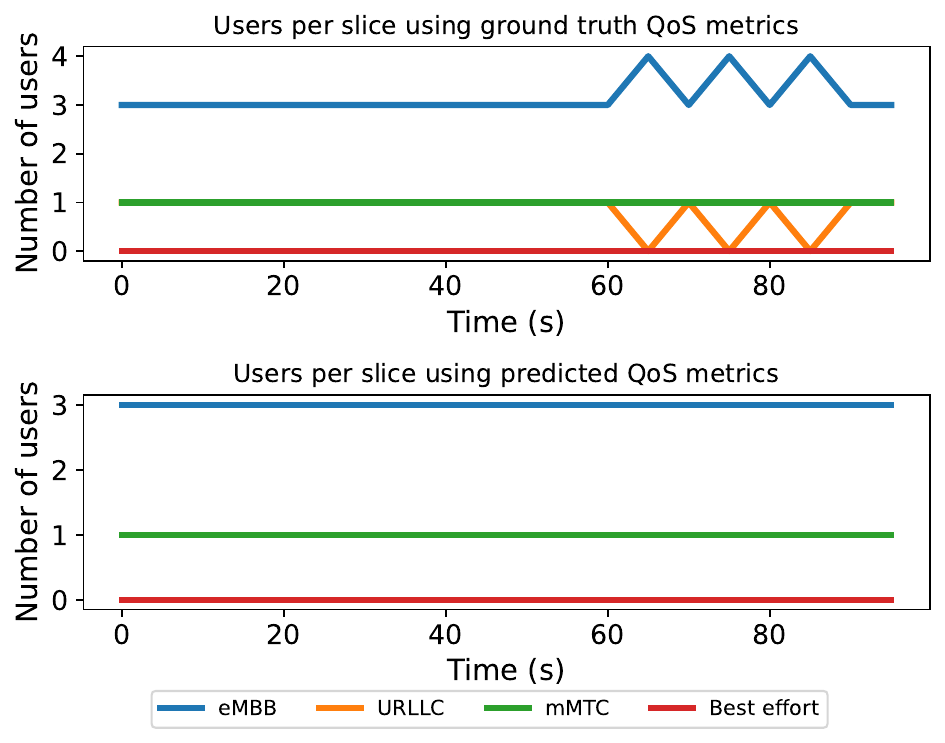}
    \caption{Number of user in each slice throughout time in a small-scale scenario.}
    \label{fig:users_in_slice}
\end{figure}

Regarding the results, few errors are observed in the slice assignment when comparing the ground-truth per-flow delay and loss with the predicted parameters. The mismatches in the user slice allocation are observed only in the interval of 60 to 95 seconds. This suggests that, under the assumptions of this scenario, the \ac{GNN}-based \ac{VTwin} model is suitable for supporting management tasks and conducting \textit{what-if} analyzes to better understand the limitations of a \ac{B5G} network prior to deployment. Furthermore, in the proposed environment, it is also possible to verify the number of users in a specific time slice, as defined in Figure~\ref{fig:users_in_slice} in the same small-scale scenario.

\begin{figure}
    \centering
    \includegraphics[scale=0.5]{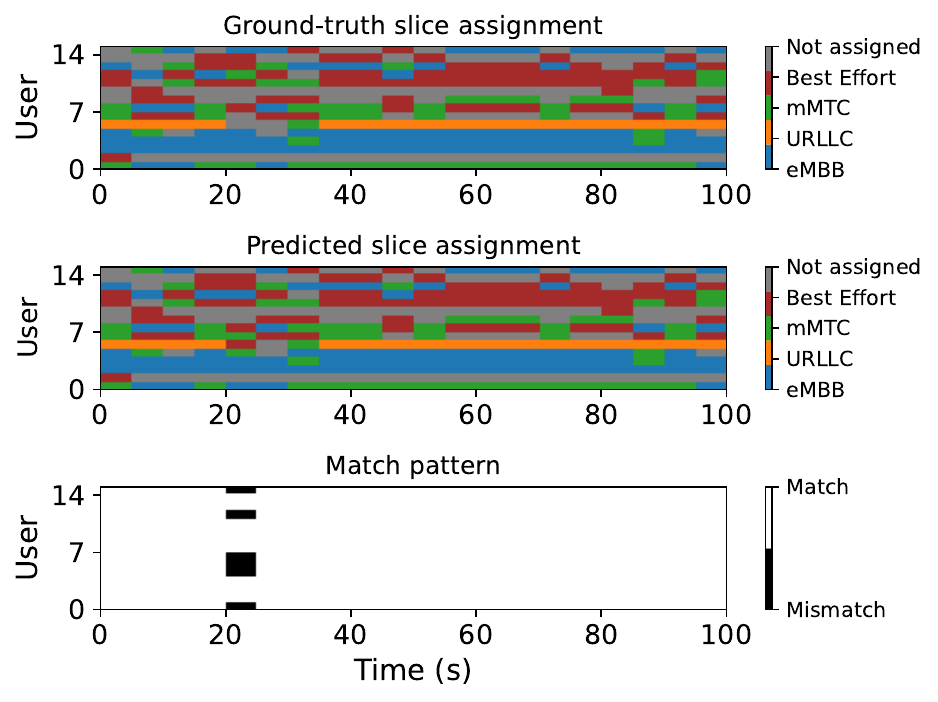}
\caption{Comparison on slice user allocation using the
predicted \ac{QoS} parameters from \ac{VTwin} and their ground truth in a mid-
scale scenario.}
    \label{fig:users_in_slice_mid_scale}
\end{figure}

When scaling up the number of \acp{UE}, \acp{gNB}, \acp{UPF}, and switches to a mid-scale scenario using the PASSION \ac{TN} topology, we still observe sporadic \ac{NDT} errors in the user-slice allocation task during the interval from 20 to 30 seconds, as depicted in Figure~\ref{fig:users_in_slice_mid_scale}. However, the overall performance remains acceptable. In this scenario, we also consider that 13 out of 15 users are experiencing congested links.

\begin{figure}
    \centering
    \includegraphics[scale=0.52]{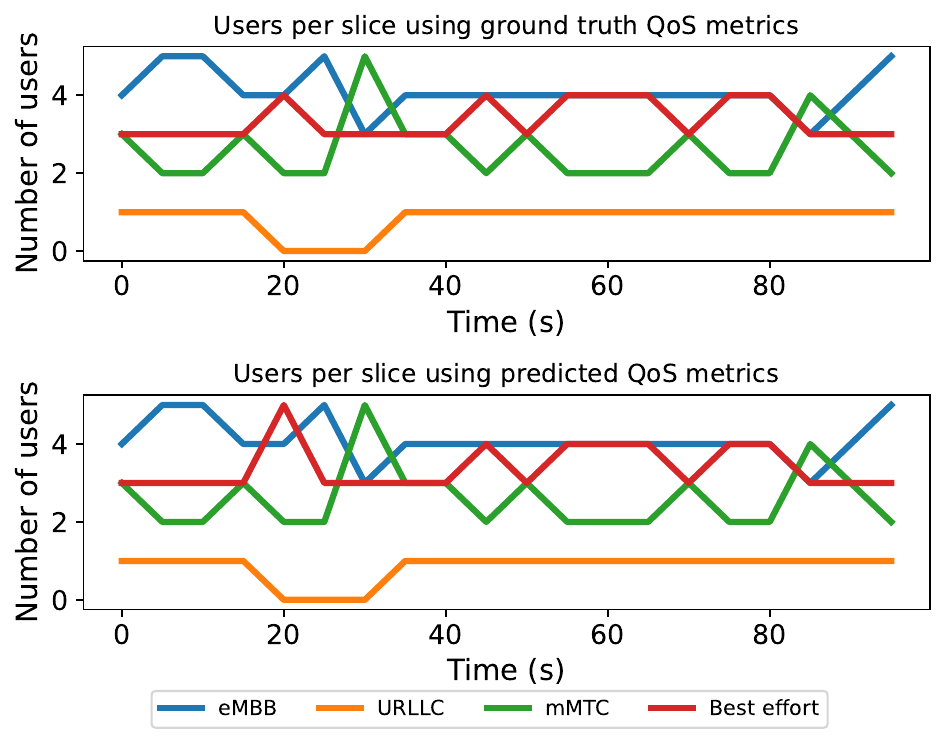}
    \caption{Number of user in each slice throughout time in a mid-scale scenario.}
    \label{fig:slice_allocation_mid_scale}
\end{figure}

Regarding the dynamics of the number of users per slice, we have Figure~\ref{fig:slice_allocation_mid_scale} depicting the behavior of each slice type in this mid-scale scenario. In this sense, during the interval from 20 to 30 seconds, we can perceive a difference in the number of users in the best effort slice compared to the ground truth behavior due to the performance of the \ac{VTwin} predictions. Moreover, since in this scenario we have a greater number of users experiencing congested links, we see a more dynamic number of users in each slice after the decision recommended by the optimization model. This dynamic behavior in user allocation also reflects the maintainability characteristic of dependable networks. Accordingly, in a real-world deployment, the dependable network service would notify users when their initially preferred service profile is no longer supported~\cite{DETERMINISTIC6G}.

\begin{figure}
    \centering
\includegraphics[scale=0.5]{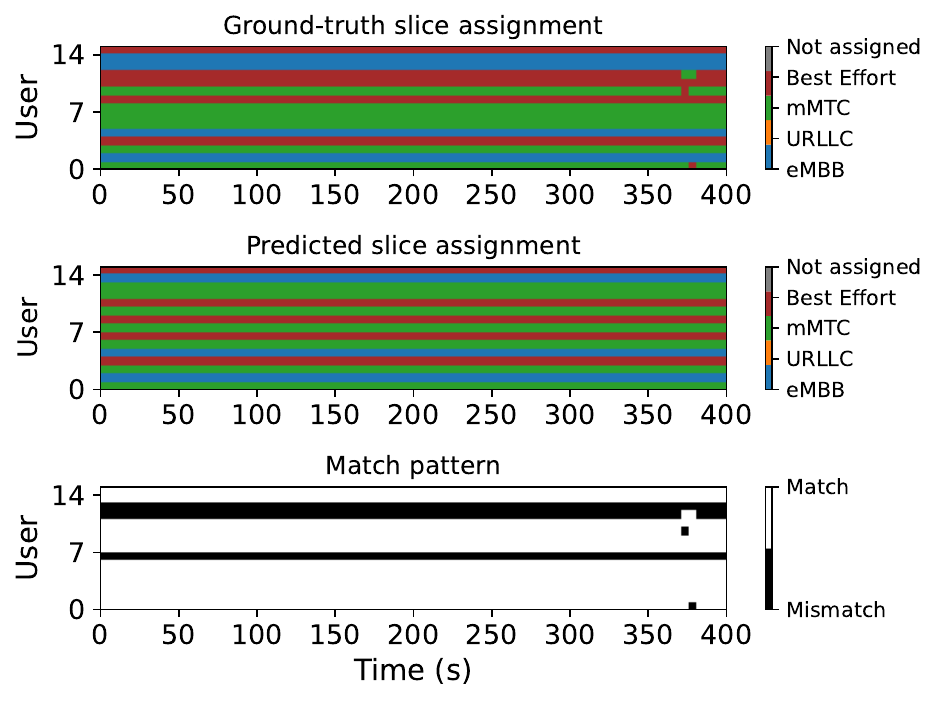}
    \caption{Comparison on slice user allocation using the predicted \ac{QoS} parameters from \ac{VTwin} and their ground truth
in a large-scale scenario.}
    \label{fig:users_in_slice_large_scale}
\end{figure}

Finally, the last validation considers the large scale parameters, with 13 out of 15 users experiencing congested links. The objective of the evaluation in this scenario is to assess the performance of the optimization model using the predicted \ac{QoS} metrics from \ac{VTwin} in a larger setting than the mid-scale one, but with the same number of users experiencing congested links, as mentioned before. In this scenario, we have acceptable accuracy, with 80\%, in the slice assignment, but a different pattern regarding the mismatch for three users, with an allocation error throughout all time intervals considered, as depicted in Figure~\ref{fig:users_in_slice_large_scale}. 

\begin{figure}
    \centering
    \includegraphics[scale=0.52]{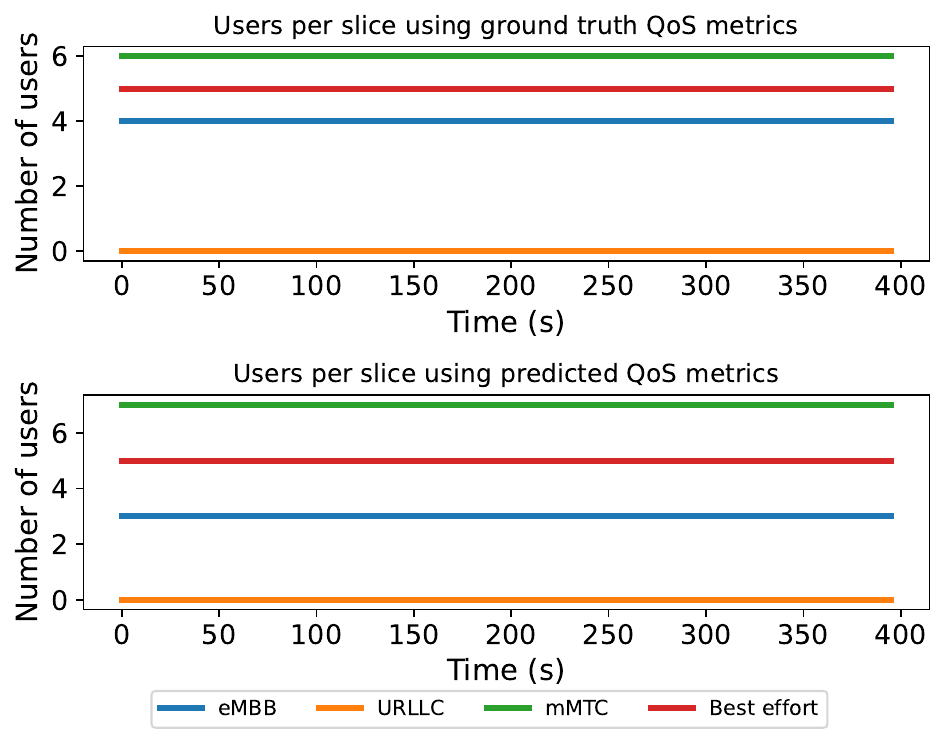}
    \caption{Number of users in each slice throughout time in a large-scale scenario.}
\label{fig:users_per_sliice_large}
\end{figure}

Furthermore, regarding the number of users per slice, we have stable behavior, as depicted in Figure~\ref{fig:users_per_sliice_large}. The only difference is the correct number of users that should be in the \ac{eMBB} and \ac{mMTC} slices. The ground truth informed us of a number of 4 users instead of 3 for \ac{eMBB}, and 6 instead of 7, for \ac{mMTC}.

All these previous results were obtained by considering the performance of the \ac{VTwin}, which is quantitatively summarized in Tables~\ref{tab:vtwin_performance_delay} and~\ref{tab:vtwin_performance_pkt_loss}, with a 95\% \ac{CI} over 10 realizations of the training and validation datasets, using the \ac{MAPE} as the loss function for the delay model and the \ac{w-MSE} for the packet loss model. These results are important for assessing the capability of the neural network and the associated error tolerance when achieving the level of accuracy required by a high-level application such as user–slice allocation. This aspect becomes particularly evident in the following results, which present a sensitivity analysis considering different upper and lower bounds for the constraint parameters.
\begin{table*}
    \centering
    \caption{Average \ac{VTwin} delay model training performance across 10 realizations considering the \ac{MAPE} as a loss function.}
    \begin{tabular}{lccc}
    \toprule
       Scenario & Average MAPE (\%) & \makecell{Standard\\ deviation MAPE} & 95\% CI \\
    \midrule
      Training loss in small-scale (delay model) & 0.607 & 0.036 & 0.607 $\pm$ 0.026 \\
      Validation loss in small-scale (delay model)  & 0.706 & 0.067 & 0.706 $\pm$ 0.047 \\ 
      \midrule
      Training loss in mid-scale (delay model) & 3.207 & 0.172 & 3.207 $\pm$ 0.123\\
      Validation loss in mid-scale (delay model)  & 3.260 & 0.253 & 3.260 $\pm$ 0.181\\
      \midrule
      Training loss in large-scale (delay model) & 2.464 & 0.007 & 2.464 $\pm$ 0.005\\
      Validation loss in large-scale (delay model)  &2.446 & 0.010 & 2.446 $\pm$ 0.007\\
    \bottomrule
    \end{tabular}
    \label{tab:vtwin_performance_delay}
\end{table*}

\begin{table*}
    \centering
    \caption{Average \ac{VTwin} packet loss model training performance across 10 realizations considering the \ac{w-MSE} as a loss function.}
    \begin{tabular}{lccc}
    \toprule
       Scenario & Average w-MSE & \makecell{Standard\\ deviation w-MSE} & 95\% CI \\
    \midrule
      Training loss in small-scale (pkt. loss model) & 0.0003 & 2.450 $\times10^{-5}$ & 0.0003 $\pm$ 1.753 $\times10^{-5}$\\
      Validation loss in small-scale (pkt. loss model)&  0.0004 & 2.446 $\times10^{-5}$ & 0.0004 $\pm$ 1.749 $\times10^{-5}$\\
      \midrule
      Training loss in mid-scale (pkt. loss model) & 0.0004 & 0.0001 & 0.0004 $\pm$ 0.0001 \\
      Validation loss in mid-scale (pkt. loss model)  & 0.0001 & 1.733 $\times 10^{-5}$ & 0.0001 $\pm$ 1.239 $\times 10^{-5}$\\
      \midrule
      Training loss in large-scale (pkt. loss model) & 8.722 $\times 10^{-5}$ & 1.548 $\times 10^{-6}$ & 8.722 $\times 10^{-5}$ $\pm$ 1.107 $\times{10^{-6}}$\\
      Validation loss in large-scale (pkt. loss model)  & 4.236 $\times 10^{-5}$ & 1.547 $\times 10^{-6}$ & 4.236 $\times 10^{-5}$ $\pm$ 1.106 $\times 10^{-6}$\\
    \bottomrule
    \end{tabular}
    \label{tab:vtwin_performance_pkt_loss}
\end{table*}

\begin{figure}
    \centering
    \includegraphics[scale=0.5]{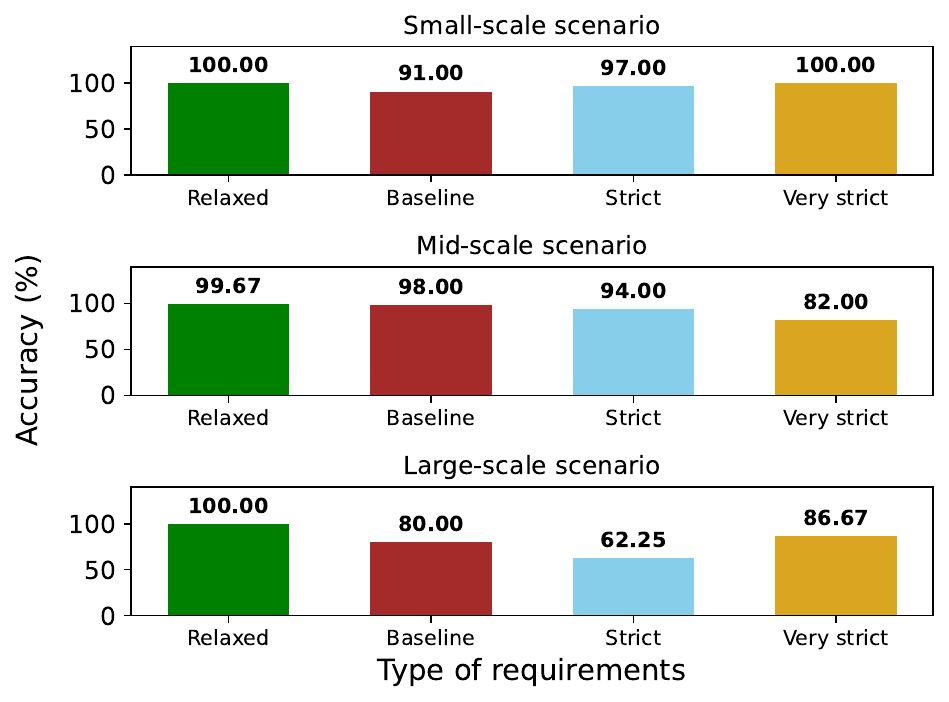}
    \caption{Global accuracy in the testing dataset (considering all users) in the slice assignment type for each network scale with different type of requirements, in this case, relaxed, baseline, strict and very strict.}
    \label{fig:all_accuracy}
\end{figure}

Thus, for the results of the sensitivity analysis regarding the slice constraints, we used a different type of requirement beyond the baseline used in the slice allocation analysis across different topology scales. Figure~\ref{fig:all_accuracy} depicts the accuracy of the optimized solution considering the predicted \ac{QoS} metrics under the four types of requirements presented in Table~\ref{tab:slice_parameter_requirement}.

\begin{figure}
    \centering
    \includegraphics[scale=0.5]{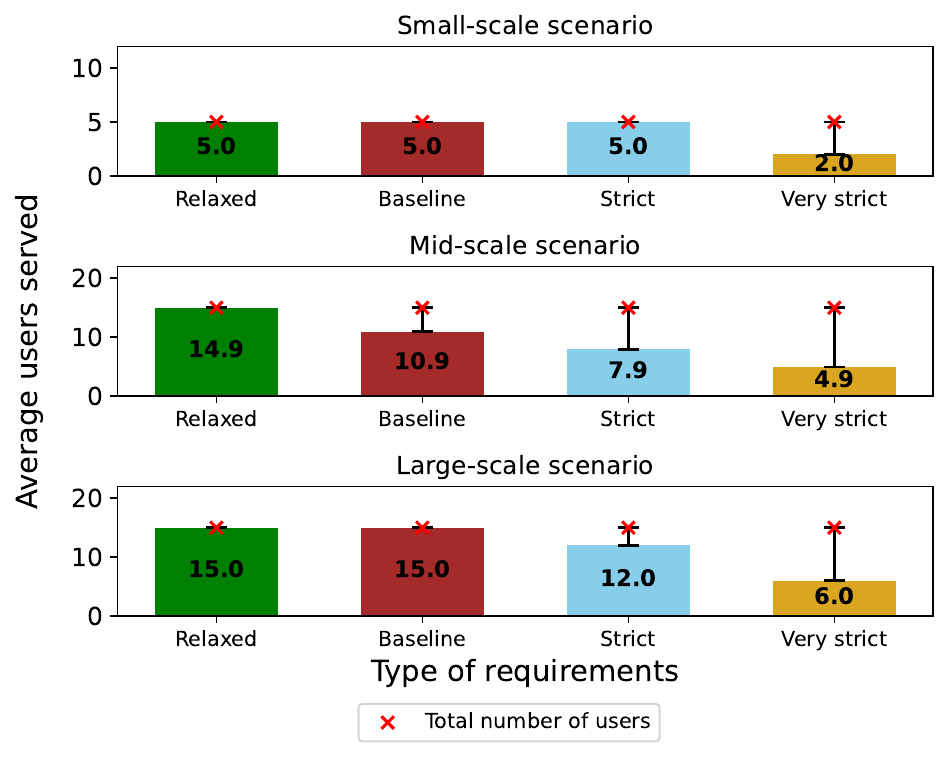}
    \caption{Average number of users served considering different type of requirements.}
    \label{fig:served_users}
\end{figure}

The variation in global accuracy observed when changing the requirements of each slice demonstrates the sensitivity of both the \ac{VTwin} and \ac{GNN} models to stringent \ac{QoS} requirements. This effect becomes particularly evident when considering a ``strict'' requirement level. In this context, the ability of the models to correctly assign users to slices depends directly on the error tolerance associated with the requirements. When the requirements are relaxed, small prediction errors may not affect the resulting slice assignment. For example, if the ground-truth reliability requirement is 0.8 and the predicted reliability is 0.81, the prediction remains within an acceptable range and does not result in a slice assignment mismatch. However, this behavior changes as the requirements become more stringent. For instance, with a reliability requirement of 0.999, even a small prediction error can lead to a different slice assignment. A predicted reliability of 0.99 instead of 0.999, although representing a relatively small absolute error, may cause the model to select a different slice, even when using prediction models with a \ac{MAPE} below 4\% and \ac{w-MSE} below 0.005 (as depicted in Tables~\ref{tab:vtwin_performance_delay} and \ref{tab:vtwin_performance_pkt_loss}). Therefore, stricter \ac{QoS} requirements reduce the tolerance for prediction errors and, consequently, have a greater impact on global accuracy in the slice assignment task. Finally, under extremely stringent requirements, the opposite effect may occur, as most users may become infeasible for allocation to any slice. This behavior can be readily identified from the predicted metrics, as the predicted \ac{QoS} values reveal when users fail to satisfy the requirements of the available slices, increasing the accuracy of the allocation. To further illustrate and contrast this behavior, Figure~\ref{fig:served_users} shows the relationship between the number of users served and the different constraint requirements. These results show that, despite the 100\% accuracy reported in Fig.~\ref{fig:all_accuracy}, this performance, in average, corresponds to only 2 out of 5 users in the small-scale scenario, 4.9 out of 15 users in the mid-scale scenario, and 6 out of 15 users in the large-scale scenario being served. Numerically, the summary of this related results is described in Table~\ref{tab:metrics_users}.

\begin{table}[!h]
\centering
\caption{Metrics related to the performance on slice allocation accuracy and the numbers of users served with different network requirements.}
\label{tab:metrics_users}

\scalebox{0.9}{\begin{tabular}{lccc}
\toprule
\makecell{Type of \\requirement} & Scale  & \makecell{Accuracy\\ (\%)} &  Avg. users served/Total users \\
\midrule
 \multirow{4}{*}{Relaxed} & Small & 100.0 & 5/5 \\ \cmidrule{2-4}
& Mid & 99.67 & 14.9/15\\ \cmidrule{2-4}
& Large & 100.0 & 15/15\\
 \midrule
 \multirow{4}{*}{Baseline} & Small & 91.0 & 5/5\\ \cmidrule{2-4}
& Mid & 98.0 &  10.9/15 \\ \cmidrule{2-4}
& Large & 80.0 & 15/15\\
 \midrule

 \multirow{4}{*}{Strict} & Small & 97.0 & 5/5\\\cmidrule{2-4}
& Mid & 94.0 & 7.9/15\\ \cmidrule{2-4}
& Large & 62.25 & 12/15 \\
 \midrule
 \multirow{4}{*}{Very strict} & Small & 100.0 & 2/5\\\cmidrule{2-4}
& Mid & 82.0 & 4.9/15\\ \cmidrule{2-4}
& Large & 86.67 & 6/15  \\
 \bottomrule
\end{tabular}}
\end{table}

\section{Conclusions and Future works}
\label{sec:conclusions}
This paper presents a data-driven \ac{E2E} \ac{NDT} specifically designed to support network slicing management, focusing on the slice-user allocation problem. We describe in detail how the \ac{E2E} \ac{B5G} network is modeled, with its main domains defined as the \ac{RAN}, the \ac{TN}, and the \ac{CN}. Leveraging this \ac{PTwin}, we formulate the optimization problem by defining the objective function and the constraints associated with slice reliability and capacity. By explicitly incorporating slice reliability requirements into the allocation process, the proposed approach contributes to dependability-oriented network slicing management, addressing reliability as a key attribute of dependable B5G networks. Subsequently, using a \ac{GNN}-based \ac{VTwin}, we provide the solver with the required inputs to determine the optimal user-slice allocation across different scenarios, ranging from small-scale settings with 5 \acp{UE} and a \ac{TN} comprising 50 nodes to larger scenarios with 15 \acp{UE} and a 250-node \ac{TN}. Based on the performance results obtained across these scenarios, we demonstrate that the proposed \ac{NDT} platform can represent network performance under varying conditions with sufficient accuracy to support reliability-aware slice-user allocation.

Future work will address the current limitations of our \ac{NDT} towards fully operational deployment. We view the technical toolchain developed in this work as a foundation for richer environments and experiments. Because the \ac{NDT} spans multiple network domains, improvements can be pursued independently by the relevant stakeholders. For example, in the short term, we aim to improve the \ac{RAN} domain by considering the effects of the propagation channel on user delay, since the current version of our environment excludes wireless-channel propagation effects (a physical-layer contribution). Hence, the natural next step is to replace UERANSIM with a simulator that models such effects, such as Duranta OpenAirInterface.\footnote{https://github.com/duranta-project/openairinterface5g}

In the long term, we aim to enhance the parametrization of our optimization framework, with particular emphasis on reliability-related parameters. In the current formulation, the delay distribution is modeled using an exponential probability distribution. Accordingly, in this related line of work, we plan to modify the architecture of the \ac{GNN} model so that it outputs the predicted standard deviation of the per-flow delay and loss. This extension is expected to substantially increase the predictive capability of the \ac{VTwin}, thereby enabling more realistic and expressive modeling scenarios using other types of distributions. Further extensions could also investigate other dependability attributes, such as network availability and resilience, broadening the applicability of the proposed \ac{NDT} to more comprehensive dependability-oriented management scenarios. 

\section*{CRediT authorship contribution statement}
\textbf{Cláudio Modesto}: Writing --- original draft, Writing --- review and editing, Visualization, Validation, Software, Methodology, Investigation, Data curation, Conceptualization. 
\textbf{Heitor Anglada}: Writing --- original draft, Software, Investigation, Conceptualization.
\textbf{Cleverson Nahum}: Supervision, Writing --- review and editing. 
\textbf{Silvia Lins}: Writing --- review and editing, Project administration. \textbf{Andrey Silva}: Writing --- review and editing, Project administration.
\textbf{Glauco Gonçalves}: Writing --- review and editing, Conceptualization, Formal analysis.  \textbf{Aldebaro Klautau}: Writing --- review and editing, Project administration, Funding acquisition.

\bibliographystyle{cas-model2-names}
\bibliography{references}

\bio{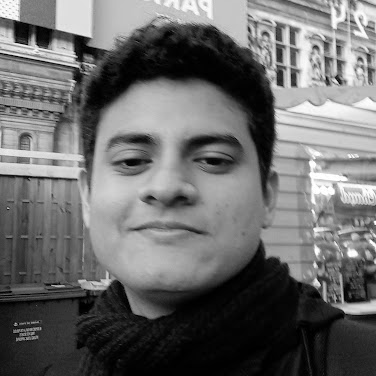}
\textbf{Cláudio Modesto} received his B.Sc. degree in computer engineering in 2024 and his M.Sc. degree in electrical engineering with an emphasis on telecommunications from the Electrical Engineering Graduate Program at UFPA in 2025, where he is currently pursuing a
Ph.D. degree. Since 2023, he has been a member of the Research and Development Center for Telecommunications, Automation, and Electronics (LASSE) and graduate student member of the IEEE. His research interests include signal processing for wireless communications, as well as machine learning and deep learning applied to graph-structured data.
\endbio

\bio{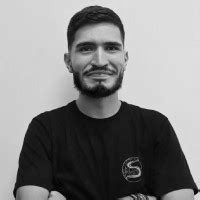}
\textbf{Heitor Anglada} received the B.Sc. degree in computer engineering from the Federal University of Pará (UFPA), Belém, Brazil, in 2025. He is currently pursuing the M.S. degree in electrical engineering with the Graduate Program in Electrical Engineering (PPGEE) at UFPA. He is a member of the Research and Development Core in Telecommunications, Automation, and Electronics (LASSE), where he works on R\&D projects focusing on 5G/B5G mobile networks and digital twins. His research interests include network slicing and modeling network reliability using SRN.
\endbio

\newpage
\bio{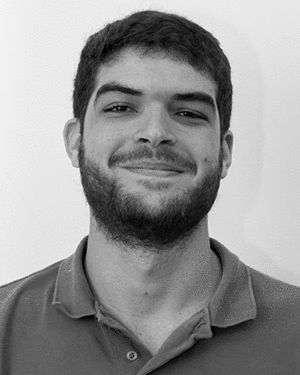}
\textbf{Cleverson Nahum} received the B.Sc. degree in computer engineering, the M.Sc. and Ph.D degrees in electrical engineering (telecommunications) from the Federal University of Pará, Belém,
Brazil, in 2019, 2021, and 2024, respectively. He is
currently a postdoctoral researcher in the SAMURAI FAPESP/SP Project, working with the Research and Development Center for Telecommunications, Automation, and Electronics (LASSE). His research interests include machine learning for wireless communications, OpenRAN, and intent-based networks.
\endbio

\bio{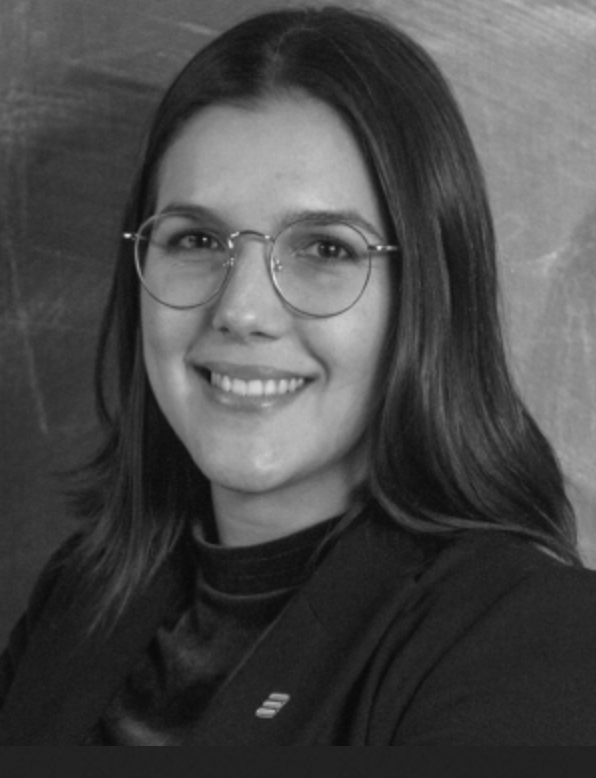}
\textbf{Silvia Lins} received a B.Sc. degree in computer engineering and
an M.Sc. degree in electrical engineering from the Federal University of
Pará (UFPA), Brazil. She is currently a senior researcher in the
network architecture and protocols area at Ericsson Brazil. Her
current research involves machine learning for 5G and beyond
network scenarios and applications. In the past, she also worked with
information-centric networks, transport networks, and 5G/6G mobile
networks.
\endbio

\bio{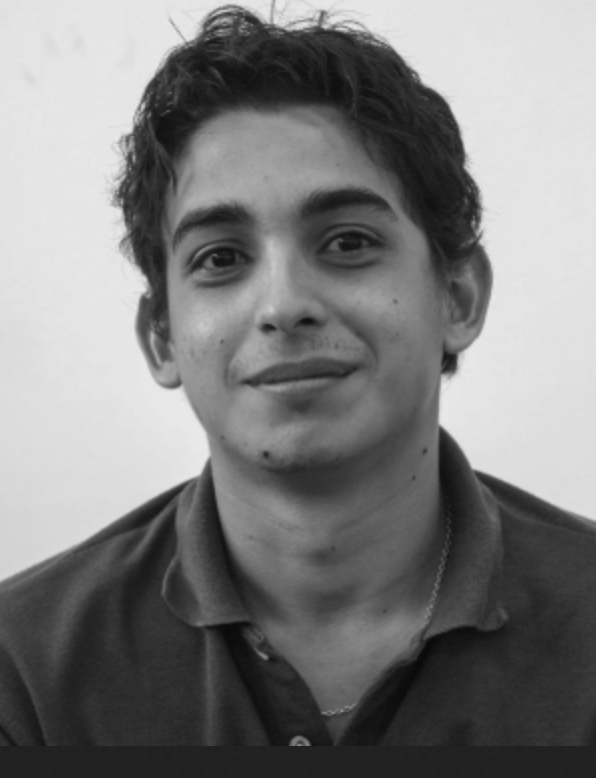}
\textbf{Andrey Silva} received the B.Sc. degree in computer engineering, the M.Sc. degree in 2015, and the Ph.D degree in electrical engineering from the Federal University of Pará, Brazil, in 2025, focusing on 5G RAN optimization in autonomous networks using intents and network digital twins. In 2023, he participated in the ITU/GNNet Challenge as a member of the m0b1us team, which won first place in the competition. He is a Senior Researcher at Ericsson Research, Brazil. His research interests include mobile network automation, intent-based networking, network digital twins, and machine learning.
\endbio
\bio{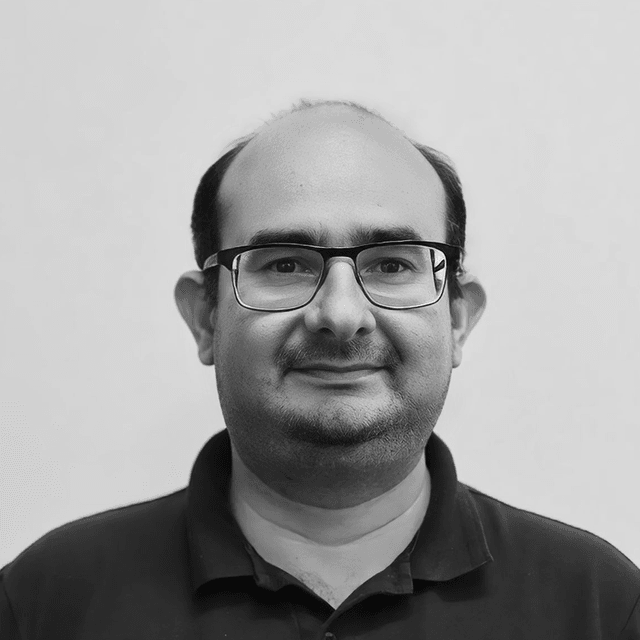}
\textbf{Glauco Gonçalves} has been an associate professor at the Federal University of Pará since 2021. Holding a PhD (2012) and an MSc (2007) in Computer Science from UFPE, and a B.Sc. in Computer Science at UFPA (2005), he has a 20-year history working on complex R\&D\&I projects funded by industry and the public sector, transforming mathematical and computational modeling into real-world solutions for computer networks and cloud infrastructures. He is a researcher with the National Institute of Science and Technology (INCT) for Signal Processing and Transmission for Environmental Analysis and Monitoring (STREAM).
\endbio

\bio{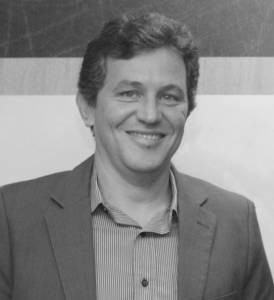}
\textbf{Aldebaro Klautau} 
received a bachelor's degree (Federal University of Pará, UFPA, 1990), M.Sc. (Federal Univ. of Santa Catarina, UFSC, 1993) and Ph.D. degrees (University of California at San Diego, UCSD, 2003) in electrical engineering. He is a full professor at UFPA, where he is the ITU Focal Point and coordinates the LASSE Research Group. He is a researcher at CNPq, Brazil, and he is a senior member of the IEEE and the Brazilian Telecommunications Society (SBrT). His work focuses on machine learning and signal processing for communication.
\endbio

\end{document}